\documentclass[journal=aaemcq,manuscript=article]{achemso}
\usepackage{orcidlink}
\usepackage{bm}
\usepackage{mathptmx}
\usepackage{epstopdf}
\usepackage{booktabs}
\usepackage{multirow}
\usepackage{hhline}
\usepackage{dcolumn}
\usepackage{subfigure}
\usepackage{amsmath}
\usepackage{mciteplus}
\usepackage{float}
\usepackage{chemformula}
\usepackage[version=3]{mhchem}
\usepackage{chemfig}
\usepackage[autostyle]{csquotes}
\usepackage{soul}
\usepackage{ulem} 
\usepackage{xr}
\usepackage{cleveref}
\usepackage[T1]{fontenc}
\usepackage{siunitx}
\usepackage{soul}
\usepackage{multirow} 
\usepackage{comment}
\DeclareSIUnit{\angstrom}{\textup{~\r{A}}}
\usepackage{caption}
\usepackage{subfigure}

\title
  {Interpretable Machine Learning and First-Principles Design of Single-Atom MXene Electrocatalysts for Selective Methane-to-Methanol Conversion}

\author{Swetarekha Ram\orcidlink{0000-0002-0813-4375}}
\affiliation{Indo-Korea Science and Technology Center (IKST),  Bangalore-560064, India}
\author{Anuroopa Behatha\orcidlink{0000-0001-8911-8862}}
\affiliation{Indo-Korea Science and Technology Center (IKST),  Bangalore-560064, India}
\author{Satadeep Bhattacharjee\orcidlink{0000-0002-6717-2881}}
\affiliation{Indo-Korea Science and Technology Center (IKST),  Bangalore-560064, India}
\email{s.bhattacharjee@ikst.res.in}

\begin{document}

\begin{abstract}
The direct conversion of methane to methanol under mild conditions remains a longstanding challenge owing to the exceptional stability of the C--H bond and the susceptibility of methanol to overoxidation. Here, we combine density functional theory (DFT) calculations with interpretable symbolic regression (SISSO) to establish a predictive framework for methane oxidation over transition-metal single atoms supported on Mo$_2$CT$_2$ and V$_2$CT$_2$ MXenes. Thermodynamic screening identifies Co@Mo$_2$CS$_2$, Co@V$_2$CS$_2$, and Fe@V$_2$CS$_2$ as the most promising catalysts, exhibiting favorable energetics for methane activation, methanol formation, and product desorption. Nudged elastic band calculations further reveal that Co@V$_2$CS$_2$ possesses the lowest C--H activation barrier (0.40 eV), followed by Fe@V$_2$CS$_2$ (0.50 eV) and Co@Mo$_2$CS$_2$ (0.65 eV), confirming the superior kinetic performance of V$_2$CS$_2$-supported catalysts. Projected density-of-states analysis identifies strong transition-metal \(d\)--oxygen \(p\) hybridization near the Fermi level as the electronic origin of the enhanced catalytic activity by promoting charge redistribution during C--H bond activation. Beyond identifying high-performance catalysts, SISSO establishes compact, physically interpretable descriptors that accurately reproduce the DFT-derived catalyst screening using only intrinsic elemental, electronic, and structural properties, eliminating the need for methane adsorption calculations during the initial screening stage. Furthermore, a multitask SISSO model identifies a unified descriptor space capable of predicting the energetics of methane adsorption, C--H activation, methanol formation, and product desorption using descriptors derived solely from the oxygen-activated catalyst. These results identify Co@V$_2$CS$_2$ as the most promising catalyst among the systems investigated and demonstrate that combining first-principles calculations with interpretable machine learning provides an efficient and transferable paradigm for the accelerated discovery of selective methane oxidation catalysts.
\end{abstract}

\maketitle

\section{Introduction}

Methane (CH$_4$), the principal component of natural gas (70--90\%), is an abundant carbon resource with a high hydrogen-to-carbon ratio. However, its global warming potential is approximately 27--30 times that of CO$_2$ over a 100-year horizon.\cite{forster2021earth} Its strong C--H bond ($\sim$439 kJ mol$^{-1}$) and tetrahedral symmetry make selective activation challenging.\cite{gao2017screening}

Conventional methane utilization relies on indirect routes, including steam reforming, dry reforming, and partial oxidation, which produce synthesis gas for subsequent chemical conversion. Despite their technological maturity, these processes require harsh conditions and multiple energy-intensive steps, often with limited selectivity.\cite{aasberg2011natural,cai2019advances,lunsford2000catalytic} Direct methane-to-methanol (MTM) conversion offers an attractive alternative because methanol is a valuable liquid fuel and chemical feedstock.\cite{guo2014direct,sushkevich2017selective,schwach2017direct,mcfarland2012unconventional,zhu2018facet,jasin2021mechanistic} However, high methanol selectivity remains difficult to achieve because methanol is more reactive than methane and can be readily overoxidized to CO and CO$_2$.\cite{lieberman2005crystal,lustemberg2018direct}

\begin{figure}
    \centering
    \includegraphics[width=0.8\linewidth]{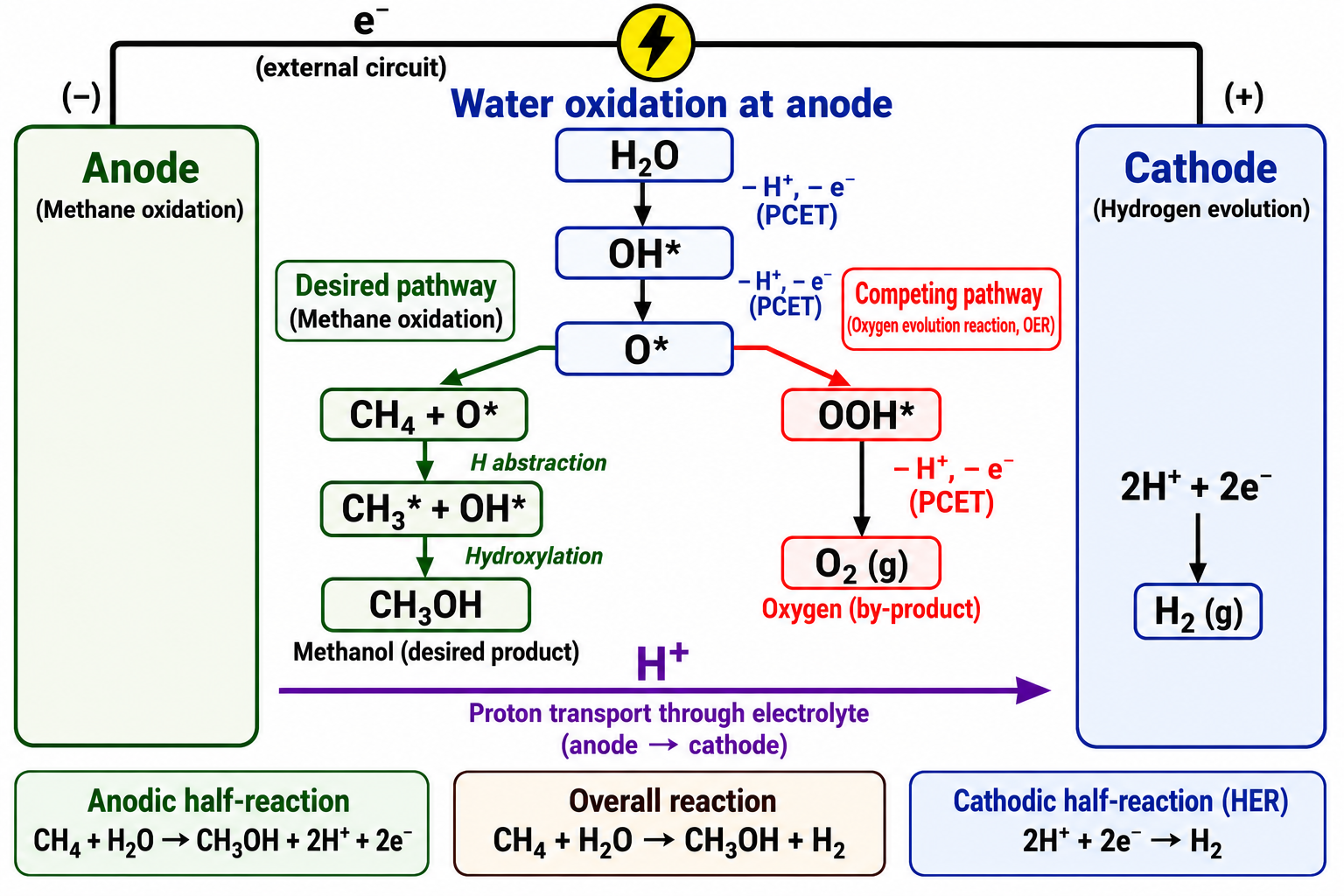}
    \caption{Schematic illustration of electrocatalytic methane-to-methanol conversion on MXene-supported single-atom catalysts. Water oxidation generates reactive oxygen intermediates (OH* and O*) through proton-coupled electron transfer (PCET). The O* species activates methane to produce methanol, while the competing pathway leads to oxygen evolution (OER). The released protons and electrons are consumed by the hydrogen evolution reaction (HER), yielding H$_2$.}
    \label{fig:reaction_scheme}
\end{figure}

Electrocatalytic methane-to-methanol (MTM) conversion offers a promising route under mild conditions, with reaction pathways tunable through the applied potential.\cite{jiang2023electrocatalytic} As illustrated in Figure~\ref{fig:reaction_scheme}, anodically generated O$^*$ activates methane via C--H bond cleavage, producing CH$_3^*$ and OH$^*$ intermediates that can form adsorbed methanol (CH$_3$OH$^*$). However, O$^*$ can also form OOH$^*$, driving the competing oxygen evolution reaction (OER), while cathodic proton reduction produces $H_2$. The overall reaction is

\begin{equation}
\ce{CH4 + H2O -> CH3OH + H2}
\label{eq:overall_MTM}
\end{equation}

with the anodic and cathodic half-reactions given by

\begin{equation}
\ce{CH4 + H2O -> CH3OH + 2H+ + 2e^-}
\label{eq:anode}
\end{equation}

\begin{equation}
\ce{2H+ + 2e^- -> H2}
\label{eq:cathode}
\end{equation}

Selective MTM conversion thus requires balancing O$^*$-mediated methane activation against OER, while promoting methanol formation and desorption and limiting its further oxidation to CH$_3$O$^*$ and other oxygenated products.\cite{gao2017screening,wang2024first,latimer2017understanding,latimer2017mechanistic,xu2024transition,kang2021active}

Single-atom catalysts (SACs) are promising catalytic materials because they maximize metal-atom utilization and provide well-defined active sites with tunable electronic structures.\cite{sun2013single,kyriakou2012isolated,qiao2011single,wang2015dynamic,zheng2026theoretical,cheng2016platinum,wang2018heterogeneous,meier2025prediction} Their catalytic performance depends not only on the isolated metal atom but also on the supporting material, which governs atomic anchoring, charge redistribution, and adsorbate binding. Among two-dimensional supports, MXenes are attractive owing to their composition-dependent electronic properties, tunable surface chemistry, and accessible surface sites.\cite{he2025mxene,bai2023applications,gogotsi2021mxenes,anasori2022mxenes,chaturvedi2023rise}

MXenes are two-dimensional transition-metal carbides, nitrides, and carbonitrides with the general formula \(M_{n+1}X_nT_x\), where \(M\) denotes an early transition metal, \(X\) represents carbon and/or nitrogen, and \(T_x\) denotes surface terminations such as O, OH, F, S, and Cl. Their electronic and surface properties depend strongly on composition, termination, defects, and processing conditions. For example, experimentally reported conductivities vary substantially across MXene compositions and preparation methods; values of approximately 4.35 and 384.6~S~cm$^{-1}$ have been reported for Mo$_2$C and V$_2$C MXenes, respectively, with higher values reported for other compositions and processing conditions.\cite{kedambaimoole2022mxene,halim2016synthesis,urbankowski20172d,gogotsi2021mxenes,anasori2022mxenes} Their accessible surface areas are likewise synthesis-dependent, with reported Brunauer--Emmett--Teller (BET) surface areas of 4.9--8.9~m$^2$~g$^{-1}$ for Mo$_2$C and approximately 9~m$^2$~g$^{-1}$ for V$_2$C.\cite{jin2022carbon} These values are representative experimental measurements rather than intrinsic constants, as etching, delamination, intercalation, and restacking influence the accessible surface area.

The compositional flexibility and tunable surface terminations of MXenes offer opportunities to regulate metal--support interactions, stabilize isolated metal atoms, and tailor the adsorption of catalytic intermediates.\cite{wang2026first,yin2026rational} However, understanding how the metal identity and surface termination jointly govern methane activation, methanol formation, and competing oxidation pathways remains essential for the rational design of MXene-supported SACs for selective methane-to-methanol conversion.

Previous density functional theory (DFT) studies have explored methane activation and methane-to-methanol (MTM) conversion on MXene-supported single-atom catalysts (SACs), including electrocatalytic MTM conversion on V$_3$C$_2$O$_2$ and methane C--H activation on Mo$_2$TiC$_2$O$_2$.\cite{xu2024transition,komen2025theoretical} These studies highlighted the roles of oxygen-intermediate electronic structure, proton affinity, and supported-metal identity in determining C--H activation and methanol selectivity.\cite{xu2024transition,komen2025theoretical} However, they focused on individual O-terminated hosts, leaving unresolved how surface termination independently influences the competing elementary steps of methane oxidation within a common host architecture.

Here, we investigate \(M_2CT_2\) MXenes, where \(M=\mathrm{Mo}\) or \(\mathrm{V}\), \(C\) denotes the carbon sublattice, and \(T_2\) represents the two-sided surface-termination stoichiometry of the computational slab. The four models are Mo$_2$CO$_2$, Mo$_2$CS$_2$, V$_2$CO$_2$, and V$_2$CS$_2$. This notation describes the idealized computational models rather than implying a unique or universal termination composition in experimentally synthesized MXenes, for which the general formula \(M_{n+1}X_nT_x\) is retained.

Mo$_2$C and V$_2$C were selected because both belong to experimentally realized MXene families, while their different transition-metal centers provide contrasting electronic environments and metal--support interactions.\cite{halim2016synthesis,kedambaimoole2022mxene,jin2022carbon,gogotsi2021mxenes,anasori2022mxenes} Their common \(M_2C\) framework enables a systematic comparison of host-metal and termination effects without changing the underlying carbide architecture. The relatively thin slab also facilitates analysis of support-induced effects on the anchored metal and adsorbed intermediates while keeping the extensive DFT calculations computationally tractable. This choice is intended to establish mechanistic trends, not to assert that \(M_2C\) phases are universally more stable or catalytically superior to thicker MXenes. The structural models and corresponding single-atom binding energies are provided in Figs.~S1 and S2, respectively, to illustrate the modeled configurations and the strength of metal--support interactions.

O and S terminations were chosen as chemically contrasting surface environments that can alter charge redistribution, metal--support interactions, and the binding of oxygen-containing intermediates.\cite{talib2021non,baskaran2022mo2cs2,wang2025first,ram2023combining,al2025mxene} Although other terminations, including OH, F, and Cl, and mixed-termination surfaces are relevant to experimental MXenes, they are beyond the scope of this study. Comparing O- and S-terminated surfaces across both hosts provides a controlled framework for examining how termination chemistry influences reactive O$^*$ formation, methane C--H activation, methanol formation and desorption, and competing oxygen evolution and overoxidation pathways.

Despite previous progress, the coupled effects of host composition and surface termination on the thermodynamics of these competing pathways remain insufficiently established for the Mo$_2$C- and V$_2$C-based SACs considered here. To address this gap, we combine first-principles calculations with interpretable machine learning using the Sure Independence Screening and Sparsifying Operator (SISSO). The study has three main contributions: (i) a systematic comparison of Mo- and V-based hosts with O and S terminations within a common \(M_2C\) framework; (ii) an examination of the competing reaction pathways, spanning reactive oxygen formation, methane activation, methanol formation and desorption, oxygen evolution, and methanol overoxidation; and (iii) the identification of quantitative, physically interpretable relationships between catalyst descriptors and reaction energetics using DFT--SISSO. Together, these analyses provide mechanistic insights and a descriptor-based framework for screening related MXene-supported SACs.

The 12 single-atom species were selected to provide a chemically diverse but computationally manageable dataset. The complete 3\(d\) series (Sc--Zn) was included to capture periodic trends associated with \(d\)-electron configuration, oxygen binding, and C--H activation, while Pd and Pt provide noble-metal comparators.\cite{xu2024transition,komen2025theoretical} These elements have also been investigated as single-atom centers on Mo$_2$C- and V$_2$C-based supports, facilitating comparison with previous studies.\cite{ram2023combining,wang2025first} Extending the dataset to additional 4\(d\)/5\(d\) and \(f\)-block elements would substantially broaden the chemical space and introduce further electronic-structure considerations. Accordingly, the SISSO descriptors were developed and evaluated within the selected set of 12 metals and four supports; their transferability beyond this chemical space remains to be established.

\section{Computational Details}

Spin-polarized DFT calculations were performed using the Vienna \textit{Ab initio} Simulation Package (VASP).\cite{kresse1993ab,kresse1996efficient} Core--valence interactions were described using the projector augmented-wave (PAW) method,\cite{blochl1994projector} and exchange--correlation effects were treated using the Perdew--Burke--Ernzerhof (PBE) functional within the generalized gradient approximation (GGA).\cite{perdew1996generalized,wang1991correlation} A plane-wave cutoff of 500 eV and a Monkhorst--Pack \(6\times6\times1\) \(k\)-point mesh were employed for all MXene supercells.\cite{monkhorst1976special} Long-range dispersion interactions were treated using Grimme's DFT-D3 correction,\cite{al2021experimental} and dipole corrections were applied along the surface normal. A vacuum spacing of 20~\AA\ was introduced along the \(z\) direction, and Gaussian smearing with a width of 0.05 eV was used.

A \(3\times3\) supercell containing one transition-metal single atom per cell was employed. The pristine MXene slabs were fully relaxed, and the top, bridge, and hollow adsorption sites were systematically examined for each metal atom. The lowest-energy relaxed configuration was selected for subsequent calculations. For the TM@MXene systems, the bottom two atomic layers were fixed, while all remaining atoms, including the supported metal atom, were allowed to relax. Structural optimizations were considered converged when the total-energy change was below \(10^{-5}\) eV and the residual atomic forces were below 0.02 eV~\AA\(^{-1}\).

Ab initio molecular dynamics (AIMD) simulations were conducted in the NVT ensemble at 300 K for 10 ps using a 1 fs time step. Starting from the optimized structures, the temperature, total energy, and structural evolution were monitored to assess the thermal and structural persistence of selected catalysts.\cite{car1985unified}

Gas-phase CH$_4$ was modeled in a cubic cell with 15~\AA\ of vacuum spacing. Atomic structures were visualized using VESTA.\cite{momma2011vesta} Bader charge analysis, magnetic moments, projected density of states (PDOS), work functions, and \(d\)-band centers were calculated to characterize the electronic properties of the catalysts and their interactions with reaction intermediates.

Reaction pathways and transition states were investigated using the climbing-image nudged elastic band (CI-NEB) method.\cite{henkelman2000climbing,henkelman2000improved} Transition-state optimizations were converged to residual forces below 0.03 eV~\AA\(^{-1}\). Zero-point energy (ZPE) and entropy corrections for adsorbed species were obtained from vibrational-frequency calculations, while gas-phase thermodynamic contributions were evaluated using the JANAF thermochemical database.\cite{chase1998janaf}

The binding energy of a transition-metal single atom on the MXene support was calculated as

\begin{equation}
E_{\mathrm{b}}
=
E_{TM_{\mathrm{SA}}@M_2CT_2}
-
\left(
E_{TM_{\mathrm{SA}}}
+
E_{M_2CT_2}
\right),
\label{eq:binding_energy}
\end{equation}
where \(E_{TM_{\mathrm{SA}}@M_2CT_2}\) is the total energy of the support with the anchored single atom, \(E_{TM_{\mathrm{SA}}}\) is the energy of an isolated transition-metal atom, and \(E_{M_2CT_2}\) is the energy of the pristine support. A more negative \(E_{\mathrm{b}}\) indicates stronger anchoring.\cite{ram2025advanced,ram2023combining}

The adsorption energy of a reaction intermediate ($X$) was evaluated as

\begin{equation}
E_{\mathrm{ads}}
=
E_{\mathrm{slab}+X}
-
\left(
E_{\mathrm{slab}}
+
E_{X,\mathrm{gas}}
\right),
\label{eq:ads}
\end{equation}
where \(E_{\mathrm{slab}+X}\), \(E_{\mathrm{slab}}\), and \(E_{X,\mathrm{gas}}\) are the total energies of the adsorbed system, the clean catalyst surface, and the isolated gas-phase species, respectively. A more negative \(E_{\mathrm{ads}}\) indicates stronger adsorption.

The activation barrier of each elementary step was determined as

\begin{equation}
\Delta E^{\ddagger}
=
E_{\mathrm{TS}}
-
E_{\mathrm{IS}},
\label{eq:barrier}
\end{equation}
where \(E_{\mathrm{TS}}\) and \(E_{\mathrm{IS}}\) are the total energies of the transition state and the initial state, respectively.

The Gibbs free-energy change of each elementary step was calculated as
\begin{equation}
\Delta G
=
\Delta E_{\mathrm{DFT}}
+
\Delta E_{\mathrm{ZPE}}
-
T\Delta S
+
\Delta G_U,
\qquad
\Delta G_U = -neU,
\label{eq:gibbs}
\end{equation}

where \(\Delta E_{\mathrm{DFT}}\), \(\Delta E_{\mathrm{ZPE}}\), and \(\Delta S\) denote the electronic reaction energy,  zero-point-energy (ZPE) correction, and entropy change, respectively; \(T=298.15\) K, \(n\) is the number of electrons transferred, \(e\) is the elementary charge, and \(U\) is the electrode potential versus the standard hydrogen electrode (SHE). The potential correction follows the computational hydrogen electrode (CHE) approach, with \(n>0\) defined for oxidation steps. The proton--electron pair was referenced to one-half of the chemical potential of H$_2$ at \(U=0\) V versus SHE, pH 0, and standard conditions. Thus, \(-neU\) applies to oxidation steps, whereas the equivalent correction for a reduction step consuming \(n\) electrons is \(+neU\). For non-electrochemical steps, such as C--H activation by adsorbed O$^*$, the potential correction is zero. No additional pH correction was applied, and reaction free energies were evaluated at \(U=0\) V versus SHE unless stated otherwise. Gas-phase thermodynamic contributions were obtained from JANAF data at 298.15 K and 1 bar,\cite{chase1998janaf} while ZPE and vibrational entropy corrections for adsorbed species were derived using the harmonic approximation. Solvation and explicit electric-field effects were not included.

The Sure Independence Screening and Sparsifying Operator (SISSO) method was employed to identify low-dimensional, physically interpretable descriptors relating catalyst properties to reaction energetics.\cite{ghiringhelli2015learning,ouyang2018sisso} The primary feature space comprised DFT-derived properties, including Bader charge transfer (\(q_{\mathrm{Bader}}\)), local magnetic moment (\(\mu\)), work function (\(\Phi_{\mathrm{WF}}\)), and \(d\)-band center (\(\varepsilon_d\)):

\begin{equation}
\Phi_0 =
\left\{
q_{\mathrm{Bader}},\mu,\Phi_{\mathrm{WF}},\varepsilon_d,\ldots
\right\}.
\label{eq:phi0}
\end{equation}

Candidate descriptors were generated using the operators
\begin{equation}
\hat{\mathcal{O}} =
\left\{
+,-,\times,\div,\exp,\sqrt{\cdot}
\right\},
\label{eq:operators}
\end{equation}
with successive feature spaces defined as
\begin{equation}
\Phi_n =
\Phi_{n-1}\cup
\hat{\mathcal{O}}\left(\Phi_{n-1}\right),
\label{eq:phin}
\end{equation}
where \(n\) denotes the feature-construction rung. Sure independence screening and \(\ell_0\)-norm sparsification were then used to identify compact linear models of the form
\begin{equation}
y=c_0+\sum_{i=1}^{m}c_i\phi_i,
\qquad \phi_i\in\Phi_n,
\label{eq:sisso_model}
\end{equation}
where \(y\) is the target reaction property, \(\phi_i\) are selected descriptors, \(c_i\) are fitted coefficients, and \(m\) is the descriptor dimensionality. Models were evaluated using \(R^2\), root-mean-square error (RMSE), and mean absolute error (MAE), with \(k\)-fold cross-validation and a held-out test set. The resulting descriptors were analyzed to identify electronic and structural factors associated with methane oxidation on the investigated single-atom catalysts.

\section{Results and Discussion}

The stability of the catalyst models was assessed by considering the underlying MXene supports, single-atom anchoring, and thermal persistence of selected supported configurations. The structural and energetic viability of the MXene supports is supported by previous theoretical and experimental investigations.\cite{rems2024pivotal,kamysbayev2020covalent,ding2023chemical} Comparative first-principles studies have reported favorable formation energies for O- and S-terminated \(M_2C\) MXenes, including Mo$_2$CS$_2$.\cite{chen2021comparative} Mo$_2$CS$_2$ has also been reported to exhibit dynamic and thermal stability based on phonon-dispersion and ab initio molecular-dynamics (AIMD) calculations.\cite{talib2023co} Similarly, both O- and S-terminated V$_2$C surfaces have been investigated using first-principles calculations,\cite{wang2021modelling} with V$_2$CS$_2$ identified as dynamically stable and energetically favorable through formation-enthalpy, phonon-dispersion, and AIMD analyses.\cite{yang2018stability} These studies provide literature-based support for the structural viability of the Mo$_2$CS$_2$ and V$_2$CS$_2$ supports considered here.

Single-atom anchoring was assessed using binding-energy calculations. Favorable anchoring of transition-metal atoms on Mo$_2$CT$_2$ and V$_2$CT$_2$ supports has been reported in previous studies.\cite{ram2025advanced,ram2023combining,wang2025first} For consistency across the present catalyst set, the binding energies of TM$_{\mathrm{SA}}$@V$_2$CT$_2$ configurations were independently recalculated. The uniformly negative binding energies indicate favorable metal--support interactions relative to the isolated-atom reference state (Figure~S2, Supporting Information). However, binding energies alone do not establish resistance to structural evolution or single-atom migration. To further examine the thermal and structural persistence of selected catalysts, AIMD simulations were performed at 300 K for 10 ps.

\begin{figure}[p] 
\subfigure[]{ \includegraphics[width=0.95\linewidth] {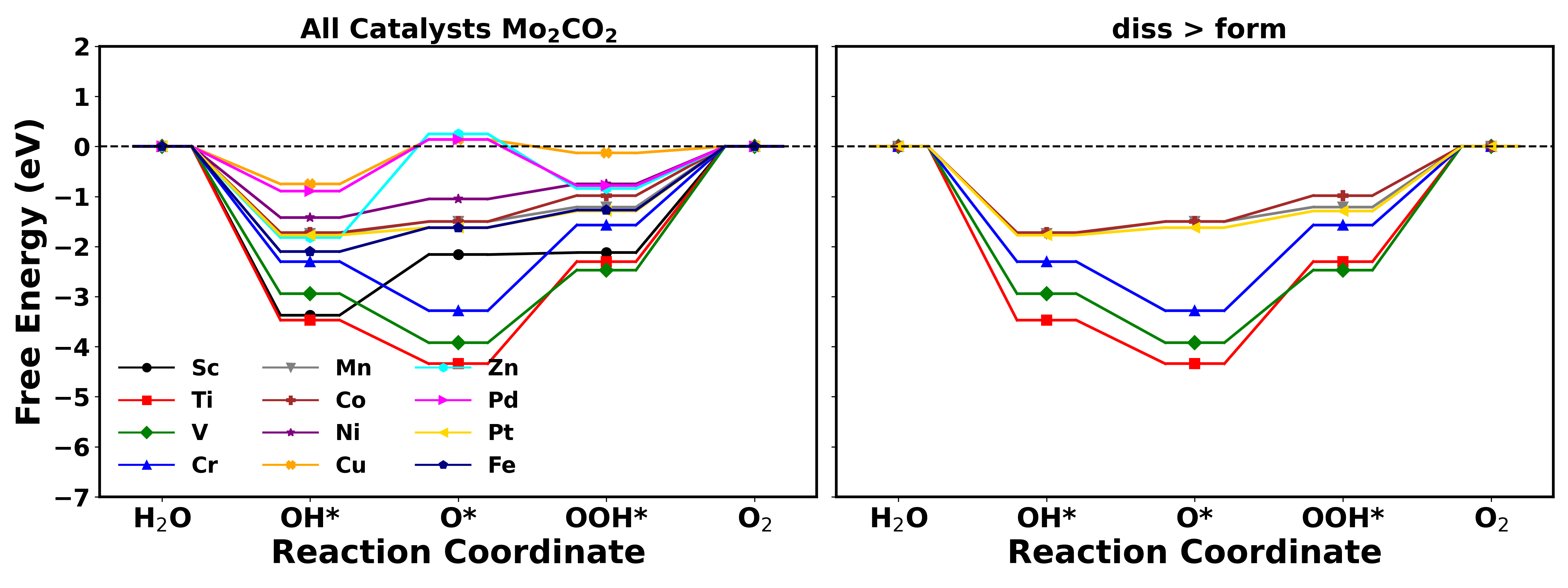} } 
\vspace{0.4cm} 
\subfigure[]{ \includegraphics[width=0.95\linewidth] {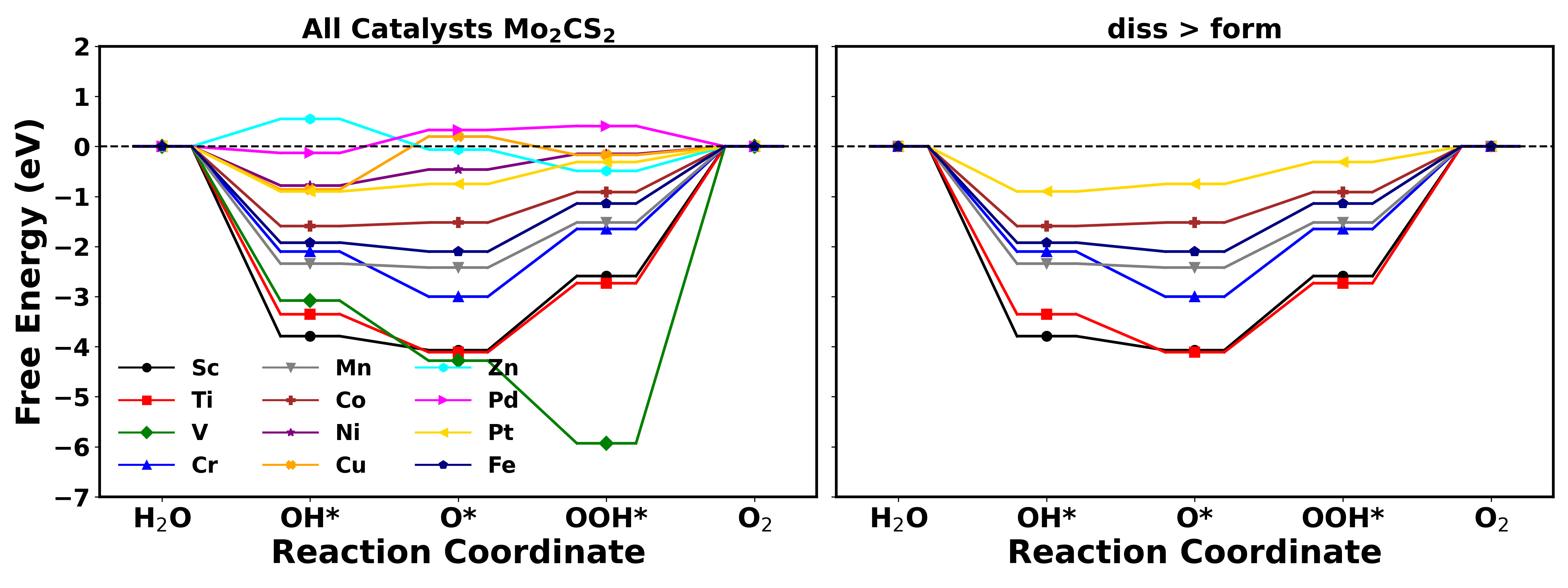} } 
\caption{Free-energy diagrams for the oxygen evolution reaction (OER) on \(TM_{\mathrm{SA}}@MXene\) catalysts at \(U = 1.23\) V: (a) \(TM_{\mathrm{SA}}@\mathrm{Mo}_2\mathrm{CO}_2\), (b) \(TM_{\mathrm{SA}}@\mathrm{Mo}_2\mathrm{CS}_2\). The free-energy profiles along the \(^* \rightarrow \mathrm{OH^*} \rightarrow \mathrm{O^*} \rightarrow \mathrm{OOH^*} \rightarrow \mathrm{O}_2\) pathway identify the potential-determining step and compare the OER thermodynamics across different MXene-supported single-atom catalysts.}
\label{fig:Freeenergy} 
\end{figure}

\subsection{Selectivity of \(O^*\) for Methane-to-Methanol Conversion}

As discussed in the Introduction (Figure~\ref{fig:reaction_scheme}), the adsorbed oxygen intermediate (\(O^*\)) plays a central role in determining the thermodynamic selectivity of electrocatalytic methane oxidation by participating in both methane C--H bond activation and the competing oxygen evolution reaction (OER).\cite{goltl2021thermodynamics,sajith2020theoretical,huo2024theoretical,gani2018understanding} Consequently, favorable \(O^*\) formation, together with its resistance to further oxidation to \(OOH^*\), is expected to promote the availability of reactive oxygen for methane activation relative to the competing OER pathway.\cite{kang2021active}

To quantify the thermodynamic formation and stability of \(O^*\), we employed the descriptors established in our previous studies.\cite{ram2023combining,ram2025advanced,ram2023unraveling} The oxygen formation potential (\(U_{\mathrm{form}}\)) represents the minimum applied potential required for \(O^*\) formation, whereas the oxygen stability potential (\(U_{\mathrm{diss}}\)) characterizes its resistance to further oxidation to \(OOH^*\):

\begin{equation}
U_{\mathrm{form}}
=
\frac{\max\left[\Delta G_{OH^*},
\Delta G_{O^*}-\Delta G_{OH^*}\right]}{e},
\label{eq:Uform}
\end{equation}

\begin{equation}
U_{\mathrm{diss}}
=
\frac{\Delta G_{OOH^*}-\Delta G_{O^*}}{e},
\label{eq:Udiss}
\end{equation}

Catalysts satisfying \(U_{\mathrm{diss}} > U_{\mathrm{form}}\) are expected to stabilize \(O^*\) against further oxidation and are therefore promising candidates for selective MTM conversion.

The calculated OER free-energy diagrams for representative \(TM_{\mathrm{SA}}@\mathrm{Mo}_2\mathrm{CT}_2\) catalysts at \(U=1.23\) V are shown in Figure~\ref{fig:Freeenergy}, while the corresponding results for \(TM_{\mathrm{SA}}@\mathrm{V}_2\mathrm{CT}_2\) catalysts are provided in Figure~S3. Applying the thermodynamic criterion \(U_{\mathrm{diss}}>U_{\mathrm{form}}\), the following catalysts exhibit a favorable potential window for \(O^*\) formation and stability against further oxidation to \(OOH^*\): Ti, V, Cr, Mn, Co, and Pt on Mo$_2$CO$_2$; Sc, Ti, Cr, Mn, Fe, Co, and Pt on Mo$_2$CS$_2$; Ti, V, Cr, and Pt on V$_2$CO$_2$; and Sc, Ti, V, Mn, Fe, and Co on V$_2$CS$_2$.

\begin{figure}
    \centering
    \includegraphics[width=0.45\linewidth]{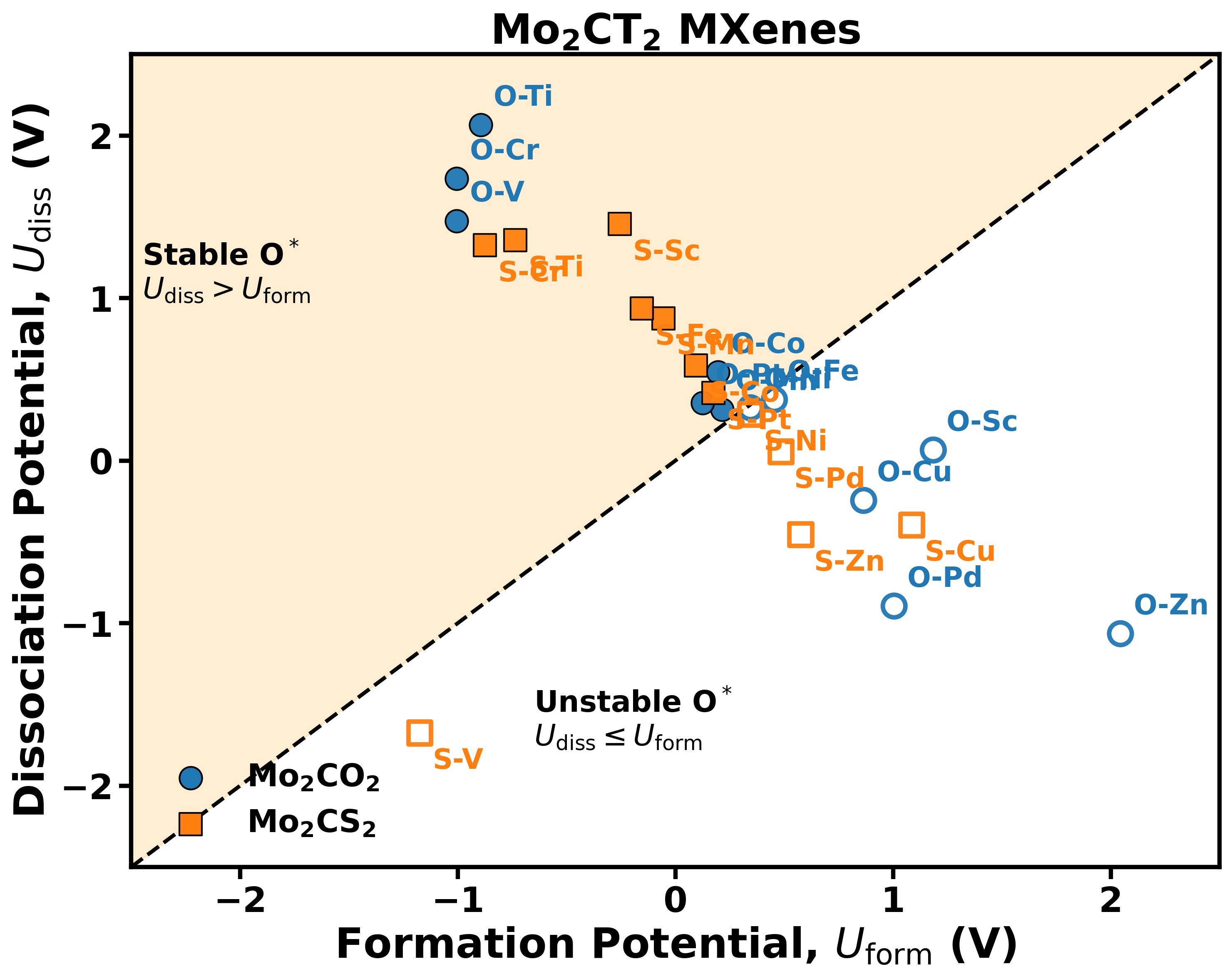}
    \includegraphics[width=0.45\linewidth]{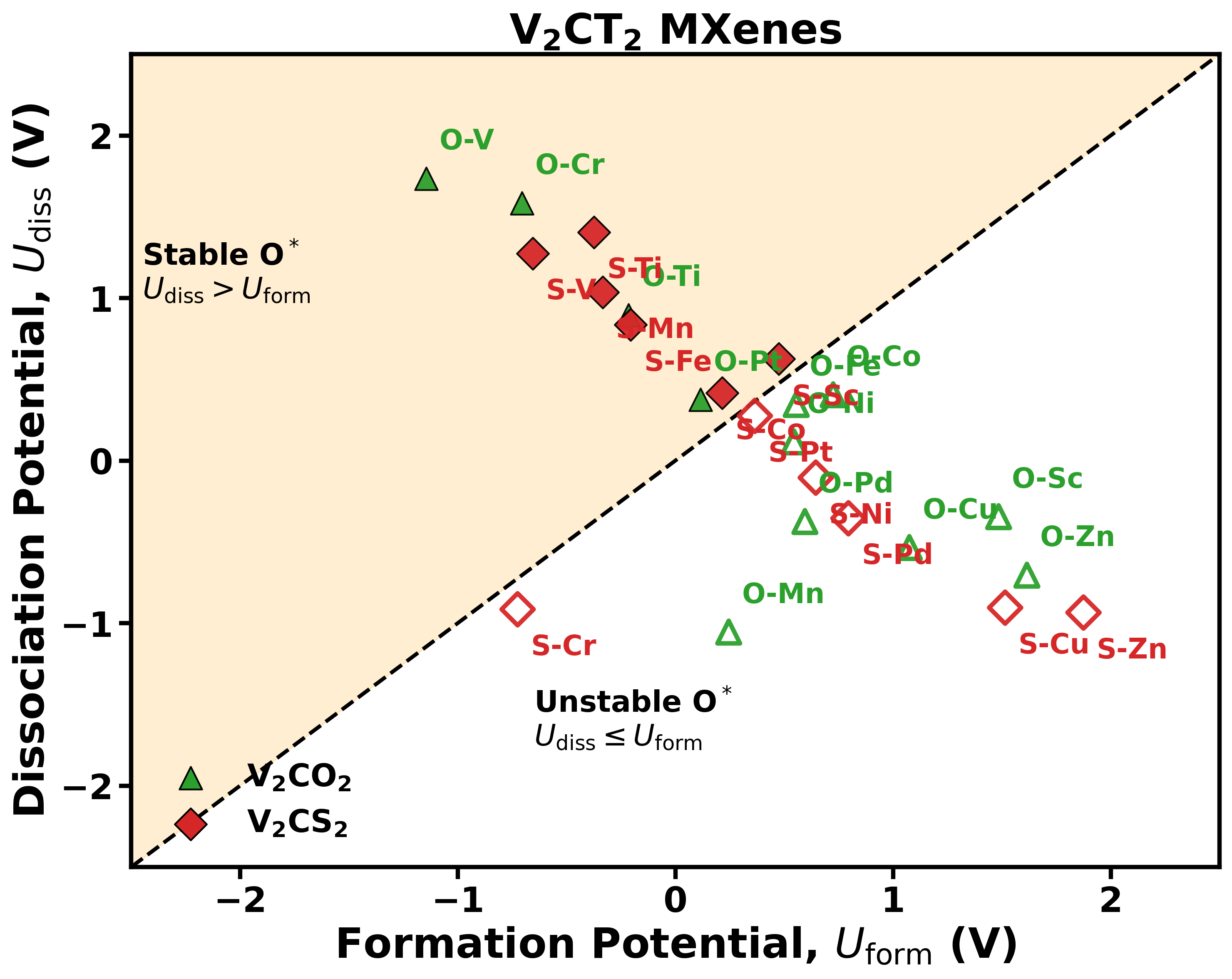}
    \caption{Stability maps of the O$^{*}$ intermediate for TM$_{\mathrm{SA}}$-decorated MXenes. (a) Mo$_2$CT$_2$ (T = O, S) and (b) V$_2$CT$_2$ (T = O, S), showing the relationship between the formation potential ($U_{\mathrm{form}}$) and dissociation potential ($U_{\mathrm{diss}}$). The dashed diagonal line ($U_{\mathrm{diss}} = U_{\mathrm{form}}$) defines the thermodynamic boundary separating the stable O$^{*}$ region ($U_{\mathrm{diss}} > U_{\mathrm{form}}$) from the unstable O$^{*}$ region ($U_{\mathrm{diss}} \leq U_{\mathrm{form}}$). Filled symbols indicate catalysts with stable O$^{*}$ intermediates, whereas open symbols denote unstable O$^{*}$ intermediates.}
    \label{fig:volcano}
\end{figure}

Figure~\ref{fig:volcano} summarizes the descriptor-based screening results. Catalysts located above the diagonal boundary, satisfying \(U_{\mathrm{diss}}>U_{\mathrm{form}}\), exhibit a favorable thermodynamic potential window for the formation and stabilization of the \(O^*\) intermediate against further oxidation to \(OOH^*\). These configurations are therefore considered promising for promoting \(O^*\)-mediated methane activation relative to the competing oxygen evolution reaction (OER). Based on this criterion, 23 of the 48 investigated \(TM_{\mathrm{SA}}@M_2CT_2\) configurations were selected for further investigation of the complete methane-to-methanol conversion pathway, including methane adsorption, C--H bond activation, methanol formation and desorption, and the competing pathway of methanol overoxidation.

\begin{figure}
    \subfigure[]{\includegraphics[width=0.46\linewidth]{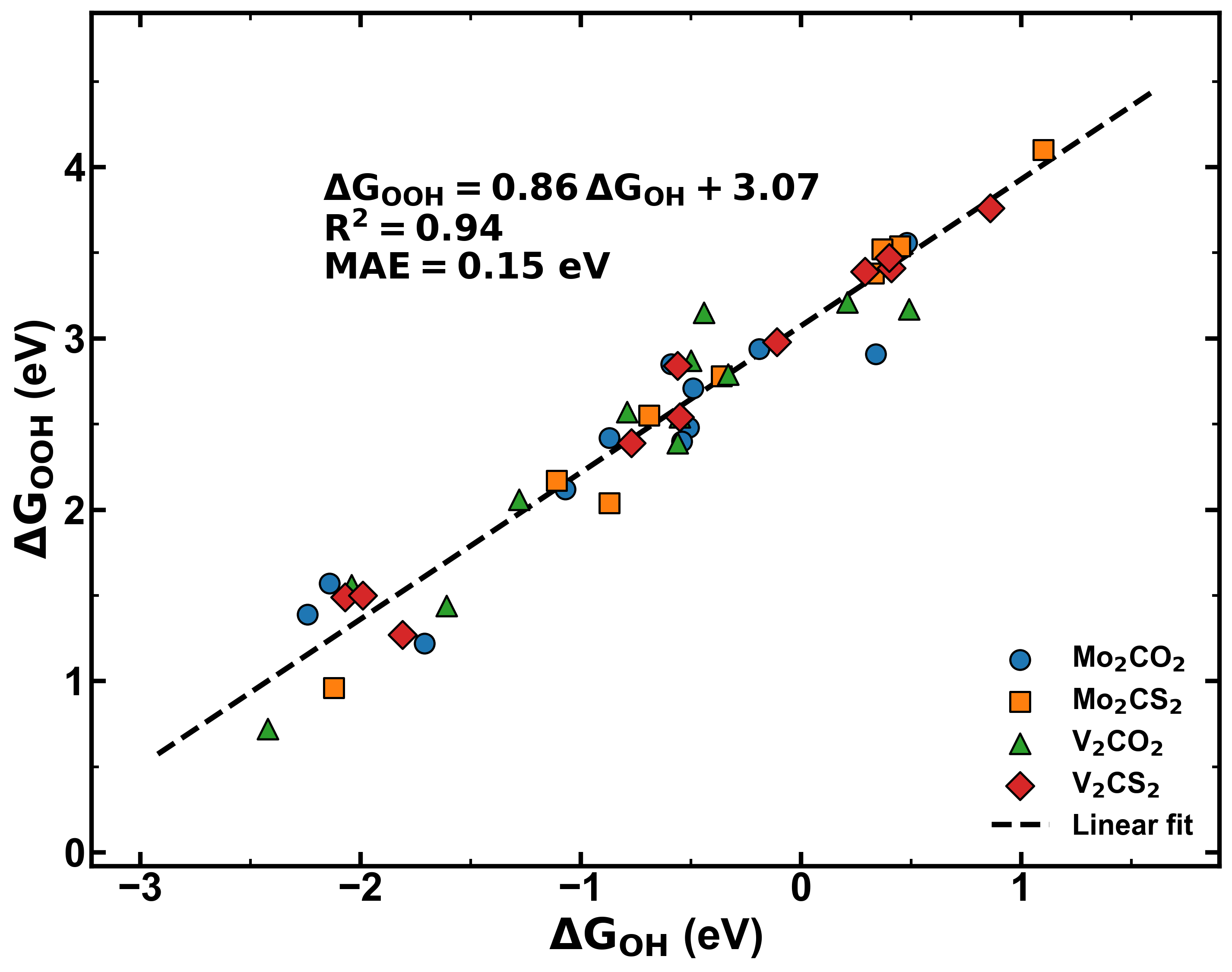}}
    \subfigure[]{\includegraphics[width=0.46\linewidth]{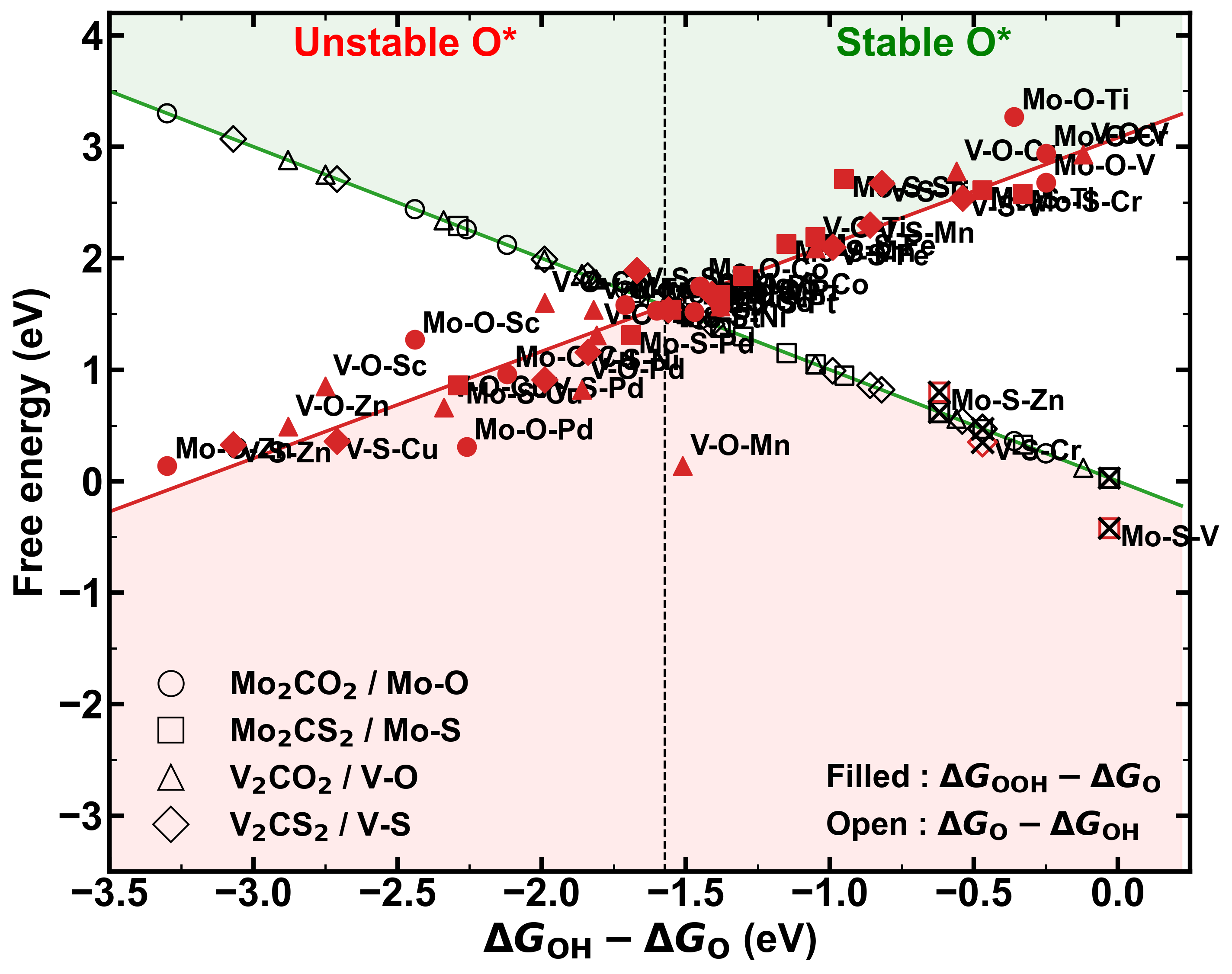}}
    \caption{Descriptor map illustrating the thermodynamic stability of adsorbed oxygen (\(O^{*}\)) on \(TM_{\mathrm{SA}}@\mathrm{MXene}\) catalysts. The descriptor \(\Delta G_{\mathrm{OH}}-\Delta G_{\mathrm{O}}\) is correlated with the competing free-energy terms \(\Delta G_{\mathrm{O}}-\Delta G_{\mathrm{OH}}\) (open symbols) and \(\Delta G_{\mathrm{OOH}}-\Delta G_{\mathrm{O}}\) (filled symbols), represented by the green and red linear scaling relations, respectively. The intersection of the two scaling relations (\(\Delta G_{\mathrm{OH}}-\Delta G_{\mathrm{O}}\approx-1.57\) eV), indicated by the vertical dashed line, defines the thermodynamic boundary between unstable and stable \(O^{*}\) adsorption. The shaded regions distinguish catalysts exhibiting weak \(O^{*}\) binding (left, red; unstable \(O^{*}\)) from those with sufficiently stabilized \(O^{*}\) intermediates (right, green; stable \(O^{*}\)), which are expected to facilitate methane C--H bond activation. Data points excluded from the linear regression are denoted by crosses.}
    \label{fig:scaling-volcano}
\end{figure}

To further assess the descriptor-based screening, the adsorption free energies of \(OH^*\), \(O^*\), and \(OOH^*\) were analyzed using established scaling relationships. As shown in Figure~\ref{fig:scaling-volcano}(a), \(\Delta G_{OOH^*}\) exhibits a strong linear correlation with \(\Delta G_{OH^*}\), described by \(\Delta G_{OOH^*}=0.86\,\Delta G_{OH^*}+3.07~\mathrm{eV}\), with \(R^2=0.94\). The near-unity slope and intercept are consistent with reported scaling relationships for oxygenated intermediates on transition-metal catalysts, supporting the consistency of the calculated adsorption energetics.\cite{arnarson2018fundamental,kang2021active}

The activity map in Figure~\ref{fig:scaling-volcano}(b) identifies the favorable \(O^*\)-binding regime for MTM conversion. Catalysts satisfying \(\Delta G_{OH^*}-\Delta G_{O^*}>-1.57~\mathrm{eV}\) are predicted to favor \(O^*\)-mediated methane C--H activation over the competing OER pathway. This criterion identifies the same 23 \(TM_{\mathrm{SA}}@(M_2CT_2)\) configurations (\(M=\mathrm{Mo,V}\)) selected by \(U_{\mathrm{diss}}>U_{\mathrm{form}}\), providing complementary thermodynamic support for the screening strategy. These catalysts were subsequently evaluated along the MTM reaction pathway.

\subsection{SISSO-Based Classification}

The descriptor map identifies catalysts satisfying \(U_{\mathrm{diss}}>U_{\mathrm{form}}\), indicating favorable thermodynamic stabilization of \(O^*\) against further oxidation to \(OOH^*\). 
We developed a SISSO-based classification model that predicts whether a catalyst satisfies \(U_{\mathrm{diss}}>U_{\mathrm{form}}\) using a compact set of elemental, electronic, structural, and charge-related descriptors~\cite{bhattacharjee2016nh3}. The model thus reproduces the DFT-derived catalyst classification without requiring explicit adsorption free-energy or methane reaction-pathway calculations during initial screening; it does not directly predict reaction energetics or overall MTM selectivity.

A descriptor pool was generated for all 48 \(TM_{\mathrm{SA}}@(Mo/V)_2CT_2\) catalysts, incorporating elemental, structural, and electronic properties of the supported single atoms and oxygen-activated surfaces. Pearson correlation analysis was used to remove strongly correlated features (\(|r|>0.90\)), yielding 15 descriptors for SISSO training. Using the catalyst classes assigned from the \(U_{\mathrm{diss}}\)–\(U_{\mathrm{form}}\) map as target labels, SISSO identified the following optimal two-dimensional descriptor:

\[
D_1=
\frac{(Z_{\rm SA}-Z_{\rm M})\,q_{\rm Bader}^{\rm SA}}
{\chi_{\rm M}-\Delta d},
\qquad
D_2=
\left(E_{d}^{\rm SA} \times r_{\rm SA-M}\right)
\left[
\left(E_{p}^{O^*}-E_{d}^{\rm SA}\right)
-
\left(IE_{\rm SA}-IE_{\rm T}\right)
\right].
\]

Here, \(Z_{\rm SA}\) and \(Z_{\rm M}\) denote the atomic numbers of the supported single atom and host metal, respectively; \(q_{\rm Bader}^{\rm SA}\) is the Bader charge of the single atom; \(\chi_{\rm M}\) is the host-metal electronegativity; and \(\Delta d=d_{\rm SA}-d_{\rm M}\) is the difference in their \(d\)-electron occupations. Furthermore, \(E_d^{\rm SA}\) and \(E_p^{O^*}\) represent the \(d\)-band center of the single atom and the \(p\)-band center of adsorbed oxygen, respectively; \(r_{\rm SA-M}\) denotes the covalent-radius mismatch; and \(IE_{\rm SA}\) and \(IE_{\rm T}\) are the ionization energies of the single atom and surface termination (O or S), respectively.

\subsubsection{Interpretation of the SISSO-Derived Descriptors}

Although the descriptors obtained through data-driven optimization rather than derived from a microscopic Hamiltonian, the SISSO descriptors contain physically interpretable contributions. Descriptor \(D_1\) combines the atomic-number difference between the single atom and host metal with the Bader charge of the supported atom. Its denominator further incorporates host-metal electronegativity and the difference in \(d\)-electron occupation. Thus, \(D_1\) represents an effective indicator of the support-modulated electronic state of the single-atom center, incorporating elemental mismatch, \(d\)-electron filling, and interfacial charge redistribution.

Descriptor \(D_2\) captures complementary geometric and electronic contributions associated with the interaction of the supported atom with \(O^*\). The prefactor \(E_d^{\rm SA} \times r_{\rm SA-M}\) combines the single-atom \(d\)-band center with its covalent-radius mismatch relative to the host metal, reflecting the potential influence of local geometry on the active-site electronic structure. The term \(E_p^{O^*}-E_d^{\rm SA}\) describes the relative energy alignment of the oxygen \(p\) states and single-atom \(d\) states, which is relevant to adsorbate--metal hybridization in the Newns--Anderson picture of chemisorption.\cite{bhattacharjee2023insights} Although \(D_2\) is not itself a Newns--Anderson model, this contribution provides a physically meaningful link to the electronic factors governing adsorbate interactions. The additional term \(IE_{\rm SA}-IE_{\rm T}\) incorporates the relative ionization energies of the single atom and surface termination, thereby introducing termination-dependent electronic effects.
Accordingly, \(D_2\) can be interpreted as an effective descriptor of the adsorbate--active-site interaction, combining \(d\)-state energetics, geometric mismatch, oxygen \(p\)--metal \(d\) level alignment, and termination-dependent contributions.


\begin{figure}
    \centering
    \includegraphics[width=0.50\linewidth]{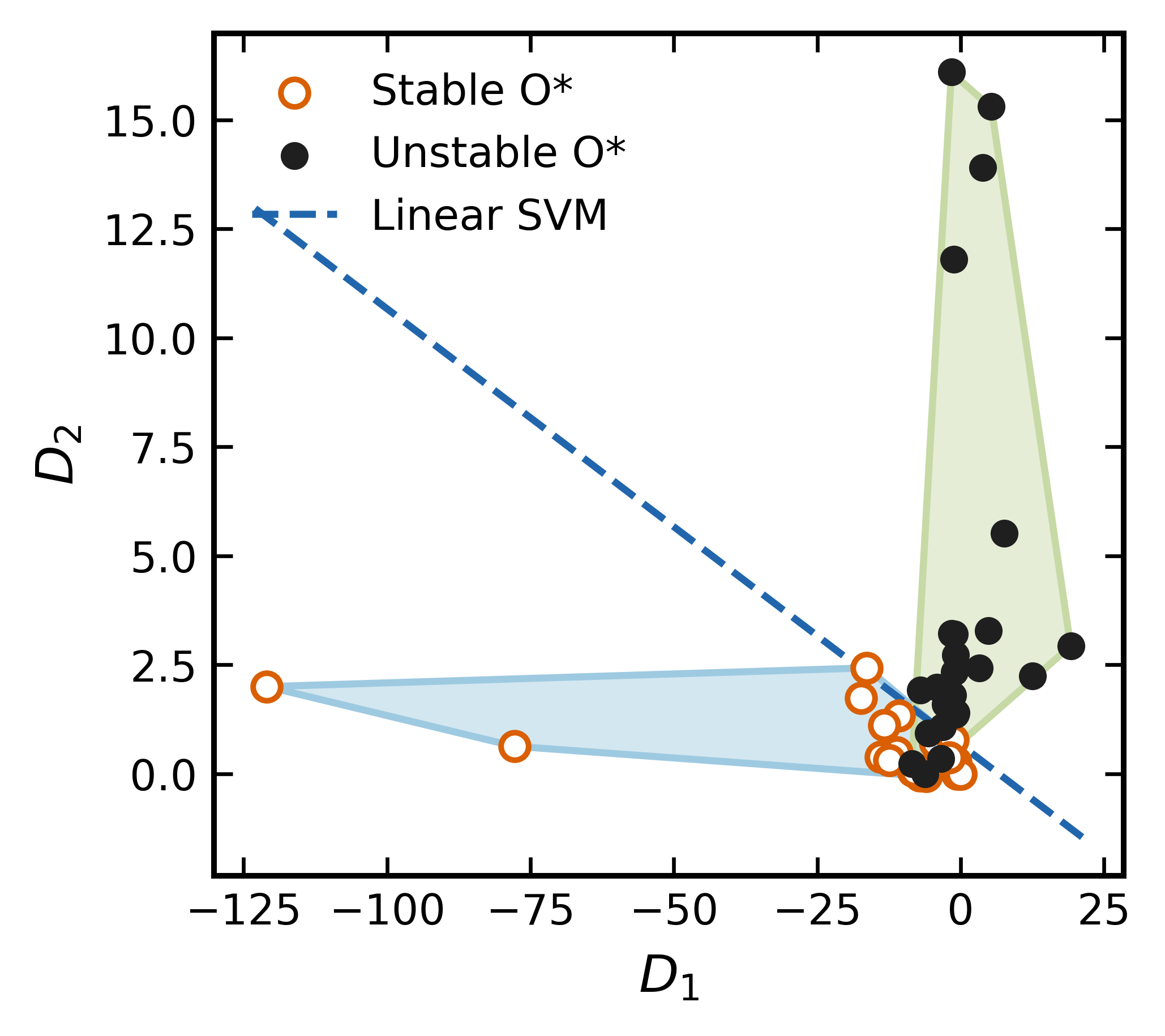}
    \caption{SISSO descriptor space ($D_1,D_2$) and the linear support vector machine (SVM) decision boundary for classifying TM$_{\mathrm{SA}}$@(Mo/V)$_2$CT$_2$ catalysts according to the DFT-derived methane-selectivity criterion ($U_{\mathrm{diss}}>U_{\mathrm{form}}$).}
    \label{fig:classification}
\end{figure}

The two descriptors capture complementary electronic and structural characteristics of the catalyst. $D_1$ reflects the support-dependent electronic environment of the single-atom centre, whereas $D_2$ incorporates its interaction with the oxygen intermediate. Their weak Pearson correlation ($r\approx0.15$) suggests limited linear redundancy, indicating that they contribute distinct information to the classification. As shown in Figure~\ref{fig:classification}, the two-dimensional SISSO descriptor space separates the catalysts according to the thermodynamic criterion $U_{\mathrm{diss}}>U_{\mathrm{form}}$, with a linear SVM defining the corresponding decision boundary. The model achieves an LOOCV accuracy of 89.6\%, correctly classifying 43 of the 48 catalysts. However, because descriptor construction was performed using the complete dataset before cross-validation, the LOOCV and six-fold cross-validation results should be interpreted as measures of classification robustness within the investigated chemical space rather than independent estimates of predictive generalization. The resulting model offers an interpretable, computationally efficient surrogate for preliminary screening against the DFT-derived thermodynamic criterion, without requiring explicit methane adsorption or reaction-pathway free-energy calculations for each candidate. Its predictions are limited to this classification task and do not directly establish MTM activity, catalytic selectivity, or transferability to chemical systems beyond the present dataset.

\subsection{Reaction Free-Energy Analysis of Methane Activation}
Having identified catalysts satisfying the \(O^*\)-stability criterion, we investigated the initial stages of methane activation on the screened \(TM_{\mathrm{SA}}@(\mathrm{Mo}/\mathrm{V})_2CT_2\) systems. The most stable \(O^*\)-adsorbed configuration was considered for each catalyst. Methane interacts weakly with the \(O^*/TM_{\mathrm{SA}}\) active site through a C--H\(\cdots\)O interaction, with adsorption energies and free energies indicating weak chemisorption to physisorption (Table~\ref{tab:CH4_CH3OH_ads}). Such moderate adsorption can facilitate subsequent activation without excessively stabilizing the initial state. Consistently, methane largely retains its tetrahedral geometry, with only minor C--H bond elongation (1.090--1.112~\AA) for most catalysts. Notable elongation occurs for Pt@Mo$_2$CO$_2$ and Pt@V$_2$CO$_2$, with C--H bond lengths of 1.20 and 1.176~\AA, respectively.

Two pathways for the initial C--H bond cleavage were considered (Eq.~\ref{eq:MTM}). In the first, hydrogen abstraction by \(O^*\) directly produces \(\mathrm{CH_3^*+OH^*}\) through proton transfer. In the alternative pathway, hydrogen spillover initially yields \(\mathrm{CH_3^*+O^*+H^*}\), followed by subsequent surface reactions. Since the initial C--H bond cleavage is a key step in methane oxidation,\cite{tang2019synergy} the reaction free energies of both pathways were compared to determine their relative thermodynamic favorability across the screened catalysts.

\begin{equation}
\small
\begin{aligned}
\mathrm{CH_4 + O^*}
\rightarrow
\begin{cases}
\textcolor{black}{\mathrm{CH_3^* + OH^*}}
& \text{(proton transfer)}\\[4pt]
\textcolor{black}{\mathrm{CH_3^* + O^* + H^*}}
& \text{(hydrogen spillover)}
\end{cases}
\\[8pt]
\textcolor{black}{\mathrm{CH_3^* + OH^*}}
\rightarrow
\mathrm{CH_3OH^*}
\rightarrow
\begin{cases}
\textcolor{black}{\mathrm{CH_3OH(g)+*}}
& \text{(desired)}\\[4pt]
\textcolor{black}{\mathrm{CH_3O^*+H^*}}
& \text{(overoxidation)}
\end{cases}
\end{aligned}
\label{eq:MTM}
\end{equation}

The calculated reaction free energies indicate that the hydrogen-spillover pathway, yielding \(\mathrm{CH_3^*+O^*+H^*}\), is thermodynamically unfavorable for all investigated \(TM_{\mathrm{SA}}@\mathrm{Mo}_2\mathrm{CO}_2\) catalysts. In contrast, direct proton transfer to \(O^*\), forming \(\mathrm{CH_3^*+OH^*}\), is consistently more favorable. Evaluation of the remaining screened \(TM_{\mathrm{SA}}@(\mathrm{Mo}/\mathrm{V})_2CT_2\) catalysts (Table~S2) revealed the same trend. Therefore, subsequent analysis focuses on the proton-transfer pathway.

\begin{figure}[t]
    \centering
    \subfigure[]{\includegraphics[width=0.45\linewidth]{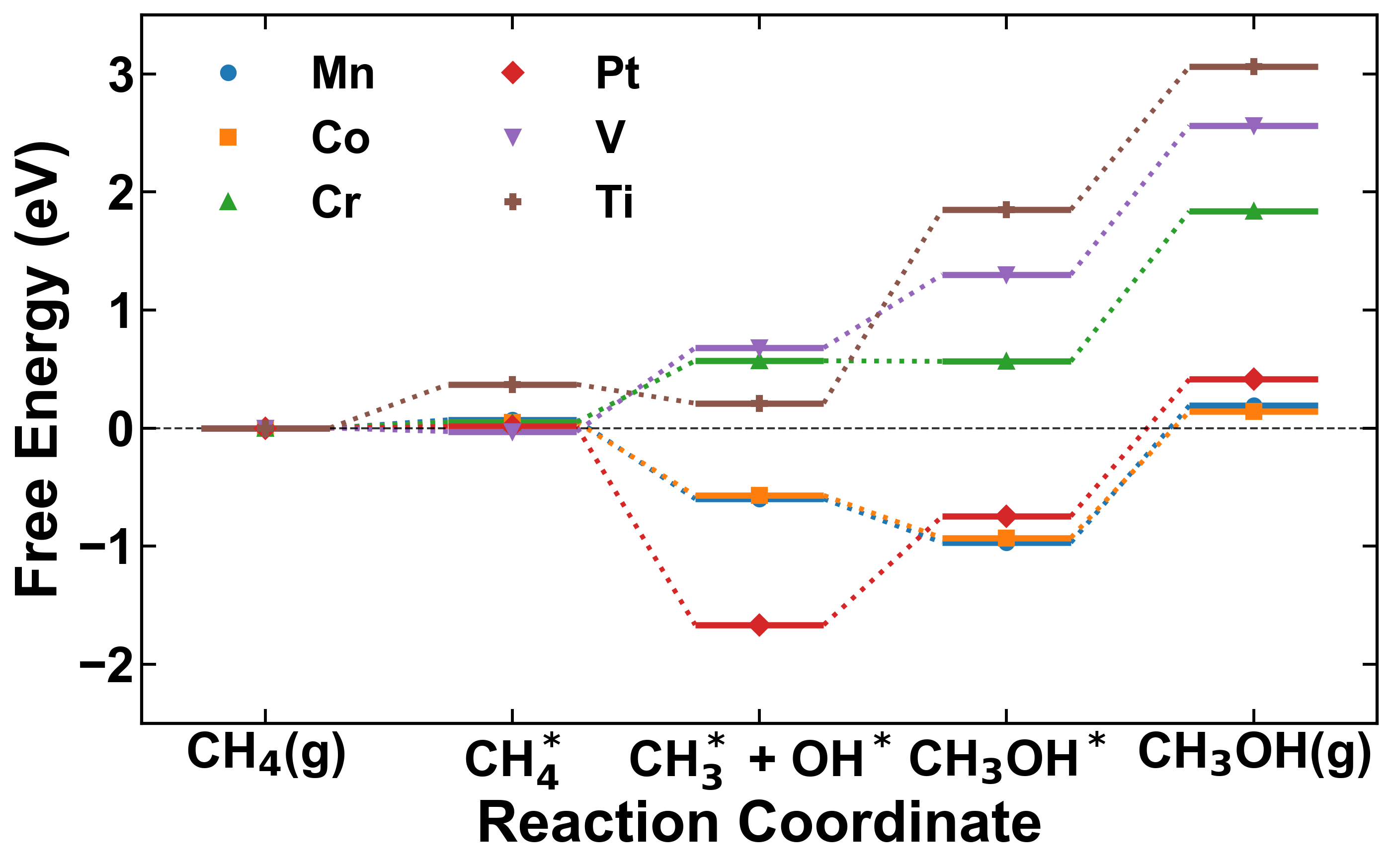}}
    \subfigure[]{\includegraphics[width=0.45\linewidth]{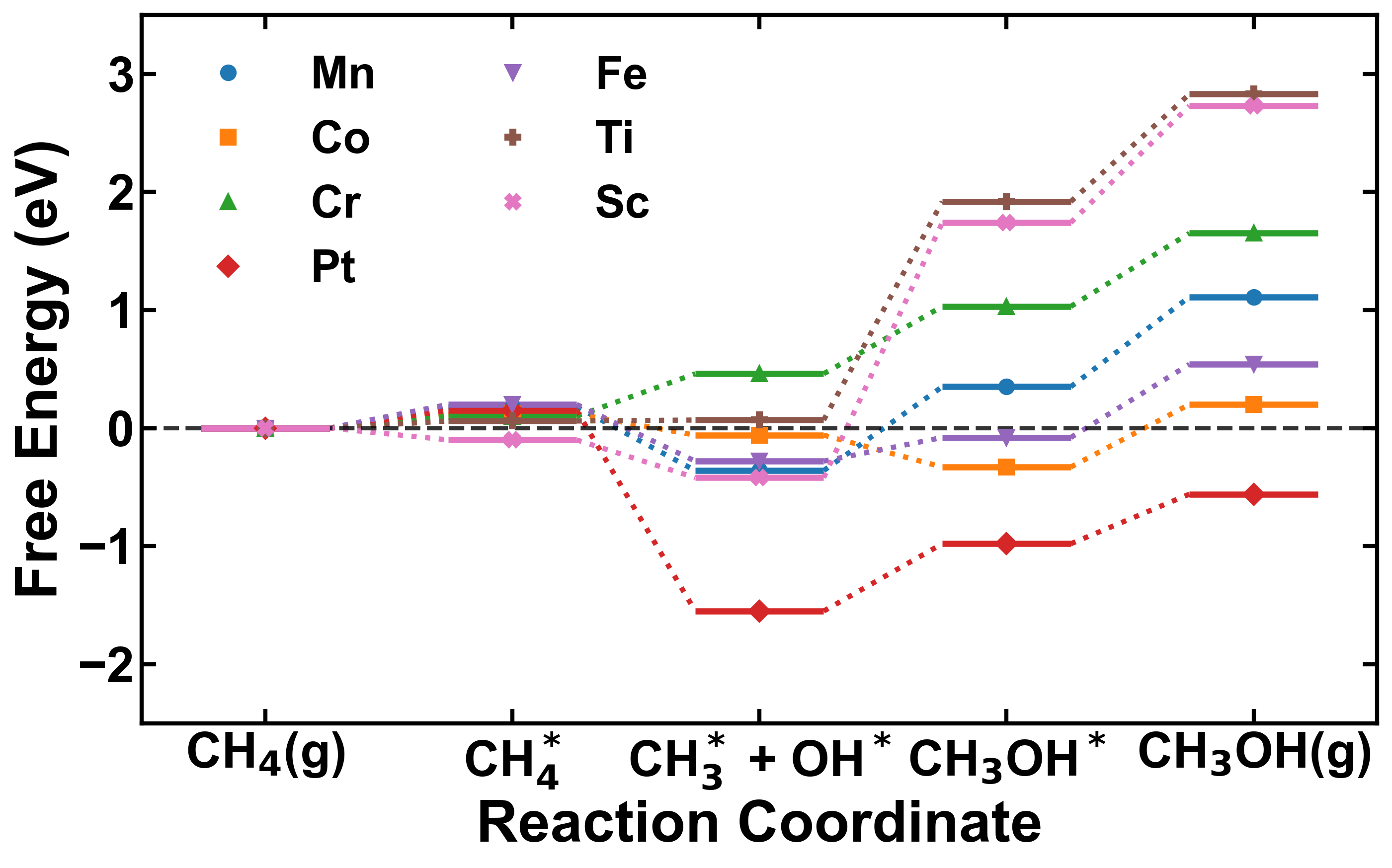}}

    \subfigure[]{\includegraphics[width=0.45\linewidth]{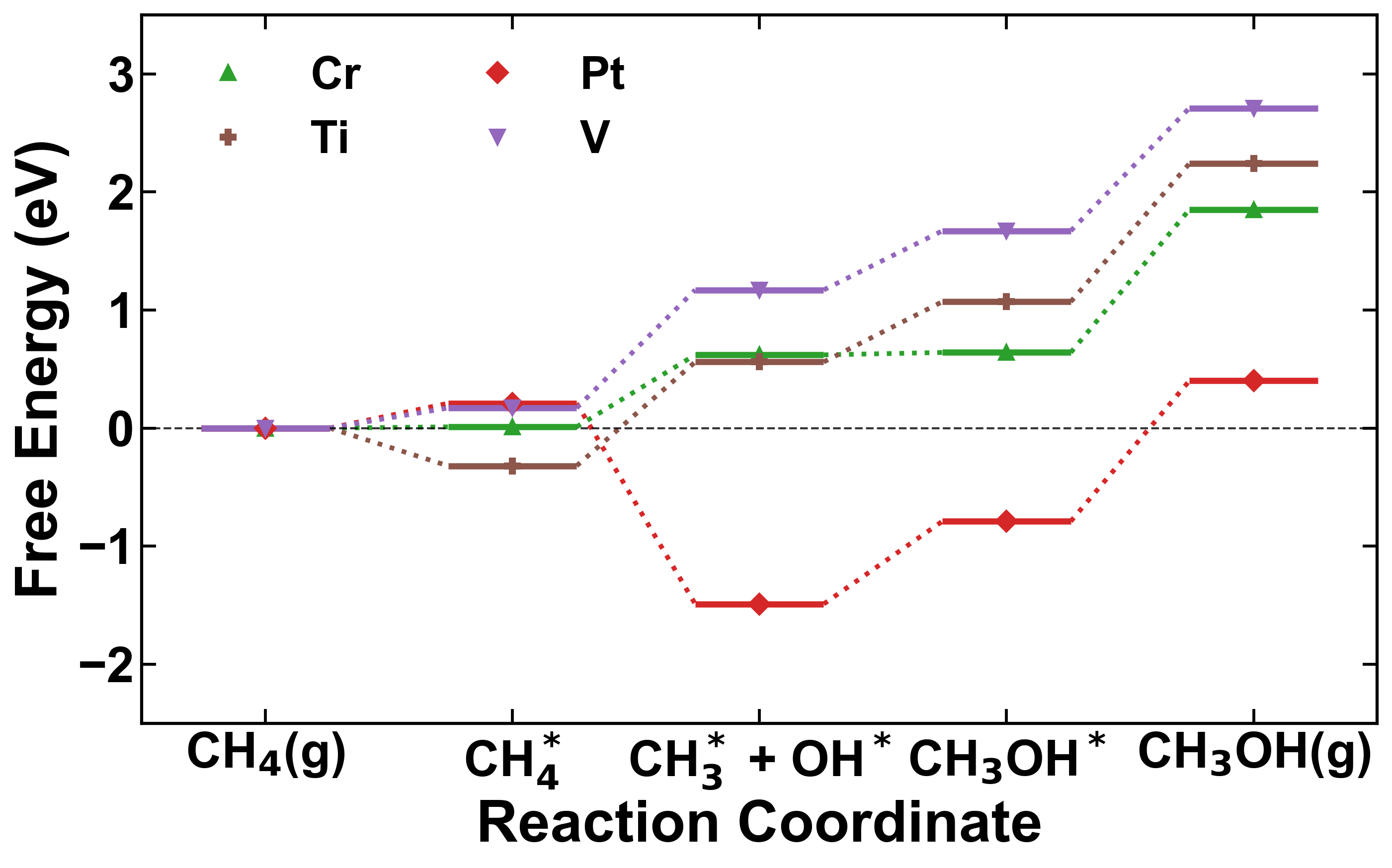}}
    \subfigure[]{\includegraphics[width=0.45\linewidth]{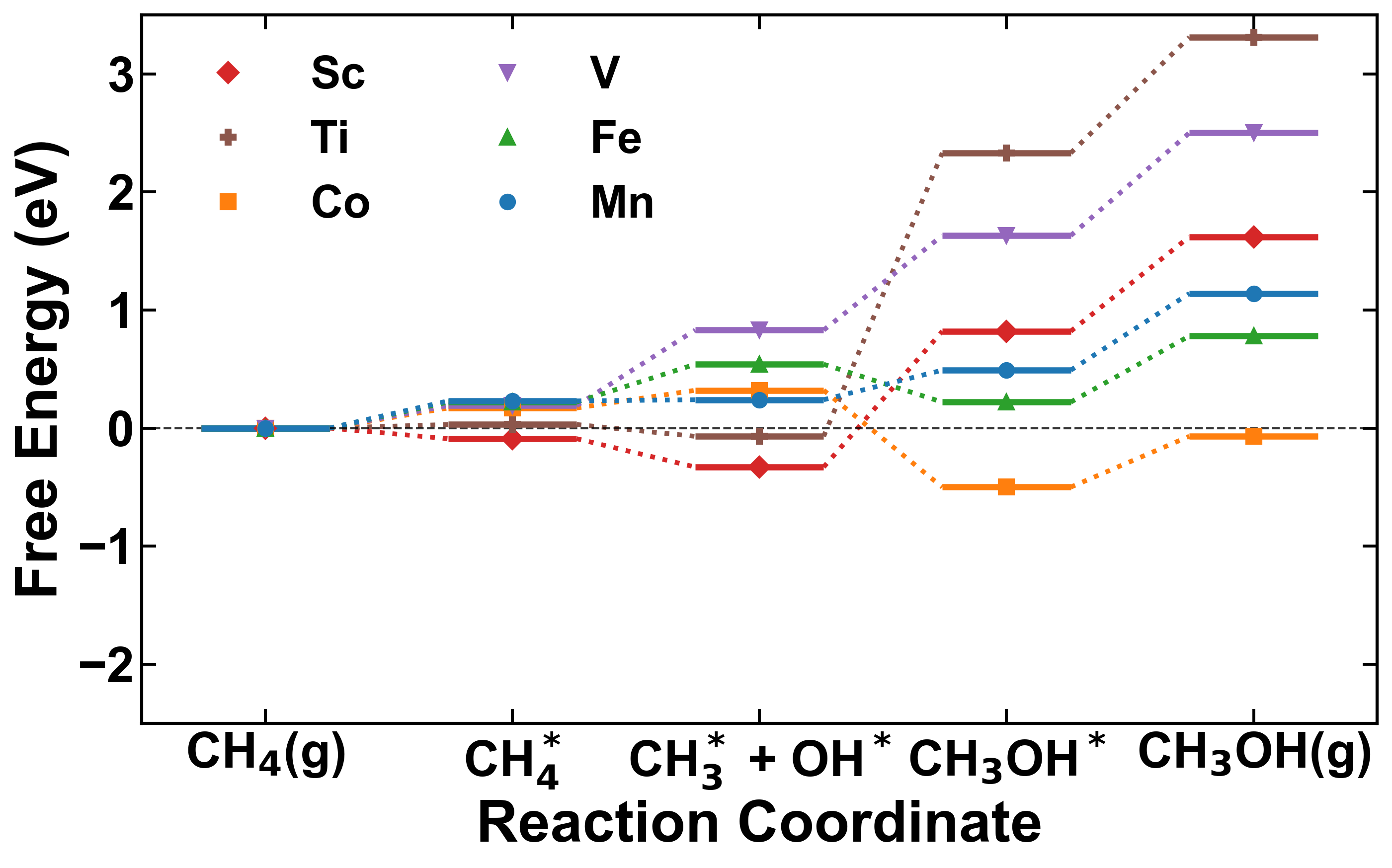}}

    \caption{Reaction free-energy diagrams for methane activation and methanol formation on (a) \(TM_{\mathrm{SA}}@\mathrm{Mo}_{2}\mathrm{CO}_{2}\), (b) \(TM_{\mathrm{SA}}@\mathrm{Mo}_{2}\mathrm{CS}_{2}\), (c) \(TM_{\mathrm{SA}}@\mathrm{V}_{2}\mathrm{CO}_{2}\), and (d) \(TM_{\mathrm{SA}}@\mathrm{V}_{2}\mathrm{CS}_{2}\) single-atom catalysts. The diagrams compare the thermodynamics of methane adsorption, C--H bond activation via the proton-transfer pathway, formation of the \(\mathrm{CH_3^*+OH^*}\) intermediate, and subsequent methanol formation. The overoxidation step (\(\mathrm{CH_3OH^*}\rightarrow\mathrm{CH_3O^*}\)) is shown only for selected catalysts discussed in the following section.}
    \label{fig:Free-energy-methane}
\end{figure}

\begin{table*}[ht]
\centering
\caption{Calculated adsorption and thermodynamic properties of methane and methanol on the selected \(TM_{\mathrm{SA}}@(Mo/V)_2CT_2\) catalysts. \(E_{\mathrm{ads}}^{\mathrm{CH_4}}\) is the methane adsorption energy, \(\Delta G_{\mathrm{CH_4(g)}\rightarrow\mathrm{CH_4^*}}\) is the free-energy change for methane adsorption, \(d_{\mathrm{C-H}}\) is the C--H bond length of the adsorbed methane molecule, \(E_{\mathrm{ads}}^{\mathrm{CH_3OH}}\) is the methanol adsorption energy, and \(\Delta G_{\mathrm{CH_3OH^*}\rightarrow\mathrm{CH_3OH(g)}}\) is the free-energy change for methanol desorption.}
\label{tab:CH4_CH3OH_ads}
\resizebox{\textwidth}{!}{
\begin{tabular}{llccccc}
\hline
Support & Catalyst &
\(E_{\mathrm{ads}}^{\mathrm{CH_4}}\) (eV) &
\(\Delta G_{\mathrm{CH_4(g)}\rightarrow\mathrm{CH_4^*}}\) (eV) &
\(d_{\mathrm{C-H}}\) (\AA) &
\(E_{\mathrm{ads}}^{\mathrm{CH_3OH}}\) (eV) &
\(\Delta G_{\mathrm{CH_3OH^*}\rightarrow\mathrm{CH_3OH(g)}}\) (eV)\\
\hline

\multirow{6}{*}{Mo$_2$CO$_2$}
& Mn & -0.36 & 0.07  & 1.108 & -1.73 & 1.16 \\
& Co & -0.29 & 0.05  & 1.100 & -1.67 & 1.07 \\
& Cr & -0.21 & 0.15  & 1.097 & -1.87 & 1.27 \\
& Pt & -0.32 & 0.13  & 1.200 & -1.76 & 1.16 \\
& V  & -0.44 & -0.03 & 1.112 & -1.83 & 1.26 \\
& Ti & -0.12 & 0.34  & 1.109 & -1.80 & 1.21 \\

\hline

\multirow{7}{*}{Mo$_2$CS$_2$}
& Cr & -0.21 & 0.11  & 1.090 & -1.18 & 0.62 \\
& Pt & -0.21 & 0.15  & 1.097 & -0.98 & 0.42 \\
& Co & -0.21 & 0.12  & 1.090 & -1.07 & 0.53 \\
& Mn & -0.22 & 0.18  & 1.096 & -1.29 & 0.76 \\
& Sc & -0.48 & -0.10 & 1.100 & -1.58 & 0.99 \\
& Ti & -0.38 & 0.06  & 1.108 & -1.51 & 0.91 \\
& Fe & -0.21 & 0.20  & 1.097 & -1.16 & 0.62 \\

\hline

\multirow{4}{*}{V$_2$CO$_2$}
& Cr & -0.21 & 0.10  & 1.097 & -1.82 & 1.20 \\
& Ti & -0.77 & -0.32 & 1.100 & -1.78 & 1.17 \\
& V  & -0.23 & 0.17  & 1.096 & -1.66 & 1.04 \\
& Pt & -0.25 & 0.21  & 1.176 & -1.82 & 1.19 \\

\hline

\multirow{6}{*}{V$_2$CS$_2$}
& Sc & -0.49 & -0.09 & 1.107 & -1.35 & 0.80 \\
& Ti & -0.38 & 0.03  & 1.110 & -1.53 & 0.97 \\
& Co & -0.17 & 0.17  & 1.097 & -0.98 & 0.43 \\
& V  & -0.19 & 0.19  & 1.097 & -1.43 & 0.87 \\
& Fe & -0.17 & 0.22  & 1.097 & -1.12 & 0.56 \\
& Mn & -0.17 & 0.23  & 1.097 & -1.21 & 0.65 \\

\hline
\end{tabular}
}
\\[1mm]
\raggedright
\label{tab:Metane-deltails}

\end{table*}

\subsection{Methane Conversion into Methanol}

The calculated free-energy profiles for methane activation and methanol formation on the screened \(TM_{\mathrm{SA}}@(\mathrm{Mo}/\mathrm{V})_2CT_2\) catalysts are presented in Figure~\ref{fig:Free-energy-methane}. The reaction energetics depend strongly on both the support composition and the identity of the anchored metal, highlighting their combined influence on MTM conversion.

Among the O-terminated systems, Pt exhibits the most favorable reaction energetics on both Mo$_2$CO$_2$ (Figure~\ref{fig:Free-energy-methane}a) and V$_2$CO$_2$ (Figure~\ref{fig:Free-energy-methane}c). Co and Mn also promote favorable methane activation on Mo$_2$CO$_2$, whereas Cr, Ti, and V exhibit positive free-energy changes for the initial C--H cleavage. On V$_2$CO$_2$, reaction energetics are generally less favorable, with Pt remaining the most promising candidate.

The S-terminated systems exhibit distinct trends. On Mo$_2$CS$_2$ (Figure~\ref{fig:Free-energy-methane}b), Pt, Co, and Fe show comparatively favorable energetics, whereas Cr and Ti are less favorable for methane activation. Notably, V$_2$CS$_2$ enhances the thermodynamic performance of Co and Fe (Figure~\ref{fig:Free-energy-methane}d). Co@V$_2$CS$_2$ exhibits the most favorable overall free-energy profile, with nearly thermoneutral methane activation followed by exergonic methanol formation; Fe@V$_2$CS$_2$ also displays favorable reaction energetics. Although Sc and Mn facilitate the initial methane activation, subsequent methanol formation is less favorable, while Ti and V exhibit substantial free-energy penalties.

These results demonstrate that favorable methane activation alone is insufficient to identify promising MTM catalysts; the energetics of subsequent methanol formation must also be considered. Although Pt performs favorably on O-terminated supports, V$_2$CS$_2$ provides a more favorable environment for Co and Fe, particularly Co@V$_2$CS$_2$. The overall catalytic potential must additionally account for the competition between methanol desorption and overoxidation, which is examined next.

\subsection{Methanol Stability, Desorption, and Overoxidation}

Selective methane-to-methanol (MTM) conversion requires methanol release before its further oxidation. As shown in Eq.~\ref{eq:MTM}, adsorbed methanol (\(\mathrm{CH_3OH^*}\)) can either desorb and regenerate the active site or undergo dehydrogenation to form methoxy (\(\mathrm{CH_3O^*}\)), a precursor to further oxidation products such as formaldehyde, CO, and CO$_2$. Therefore, favorable methanol desorption and thermodynamically unfavorable methoxy formation are desirable for promoting methanol release relative to competing surface reactions.

The adsorption energies  (Table~\ref{tab:CH4_CH3OH_ads}) reveal stronger methanol binding on O-terminated MXenes (\(-1.66\) to \(-1.87\) eV) than on S-terminated surfaces (\(-0.98\) to \(-1.58\) eV). Consistently, the calculated methanol desorption free energies are higher for O-terminated systems (1.04--1.27 eV) than for S-terminated systems (0.42--0.99 eV), indicating more favorable thermodynamic product release from the latter. This trend agrees with previous studies emphasizing the importance of product desorption in MTM catalysis.\cite{bunting2022understanding,jia2024computational,dutta2026single} Among the investigated catalysts, Pt@Mo$_2$CS$_2$ exhibits the lowest methanol desorption free energy (0.42 eV), followed by Co@V$_2$CS$_2$ (0.43 eV), Co@Mo$_2$CS$_2$ (0.53 eV), and Fe@V$_2$CS$_2$ (0.56 eV). Cr@Mo$_2$CS$_2$ and Fe@Mo$_2$CS$_2$ also show relatively favorable desorption free energies (0.62 eV).

To further assess the thermodynamic competition between methanol release and methoxy formation, the free-energy change for the dehydrogenation reaction \(\mathrm{CH_3OH^* \rightarrow CH_3O^* + H^*}\) was evaluated (Figure~S4 and Table~S2). For Co@V$_2$CS$_2$, Co@Mo$_2$CS$_2$, and Fe@V$_2$CS$_2$, methoxy formation is thermodynamically less favorable than methanol desorption, suggesting a thermodynamic preference for product release. In contrast, methoxy formation is thermodynamically more favorable for Fe@Mo$_2$CS$_2$ and Pt@Mo$_2$CS$_2$, despite the particularly favorable methanol desorption free energy of the latter. Co@Mo$_2$CO$_2$ and Mn@Mo$_2$CO$_2$ are notable exceptions to the general trend of less favorable methanol desorption on O-terminated supports, and their competing reaction energetics are discussed in Figure~S4 and Table~S2.

Collectively, these results demonstrate that identifying promising MTM catalysts requires consideration of methane activation, methanol formation, product desorption, and competing surface reactions. Although Pt@Mo$_2$CS$_2$ exhibits the most favorable methanol desorption thermodynamics, methoxy formation remains thermodynamically competitive. By comparison, Co@V$_2$CS$_2$ combines favorable methane activation and methanol formation energetics with relatively favorable methanol desorption and a thermodynamic preference against methoxy formation. Co@Mo$_2$CS$_2$ and Fe@V$_2$CS$_2$ also exhibit favorable thermodynamic characteristics. These comparisons indicate relative thermodynamic favorability but do not establish the rates of the competing pathways or kinetic suppression of methanol overoxidation. A definitive assessment of kinetic selectivity requires activation barriers for methanol desorption and dehydrogenation, potentially supported by microkinetic analysis.

\begin{figure}
    \subfigure[]{\includegraphics[width=0.465\linewidth]{SISSO_2D_DeltaG_CH4g_to_CH4star.png}}
     \subfigure[]{\includegraphics[width=0.45\linewidth]{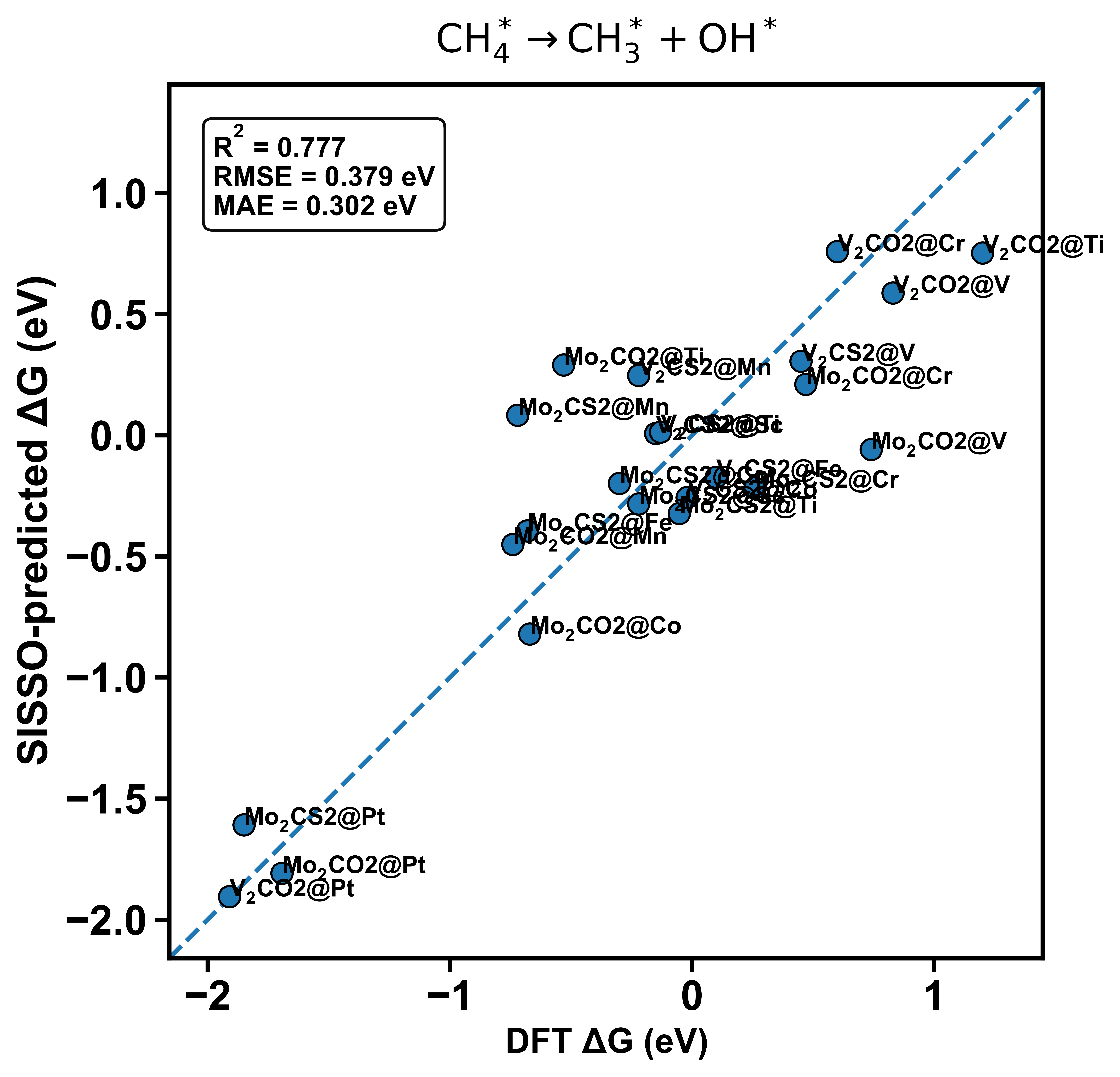}}
     \subfigure[]{\includegraphics[width=0.45\linewidth]{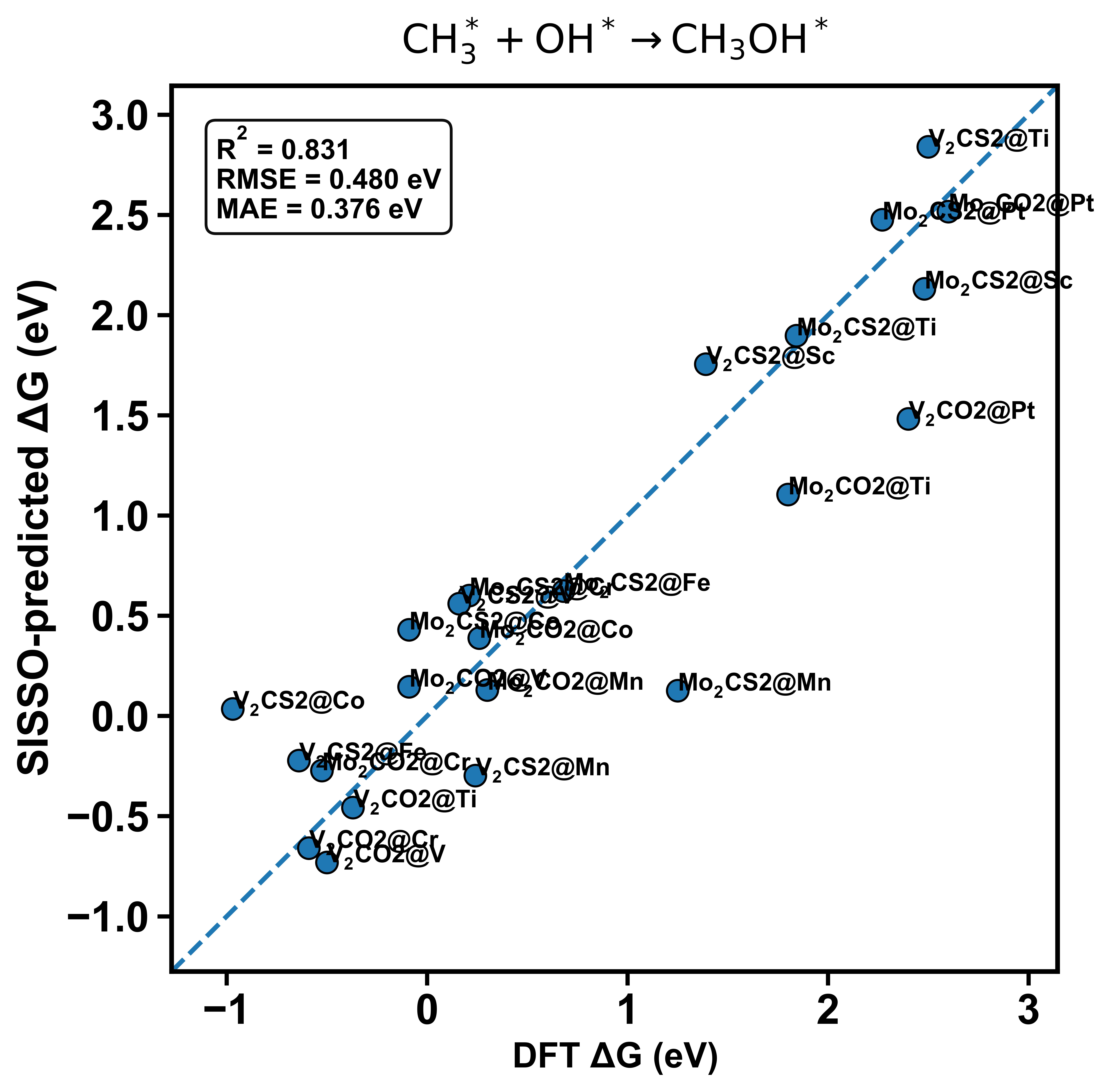}}
       \subfigure[]{\includegraphics[width=0.475\linewidth]{SISSO_2D_DeltaG_CH3OHstar_to_CH3OHg.png}}
\caption{Parity plots comparing the DFT-calculated and SISSO-predicted free energies for the four elementary reaction steps involved in the direct oxidation of methane to methanol on selective MXene-supported single-atom catalysts. The black diagonal line represents perfect agreement between the predicted and DFT values. The corresponding statistical metrics ($R^2$, Pearson correlation coefficient, RMSE, and MAE) are shown in each panel.}
\label{fig:SISSO_parity}
\end{figure}

\section{Feature Selection and Descriptor Construction}

To identify physically meaningful descriptors governing methane oxidation, SISSO analysis was performed using the 23 catalysts predicted to be selective for methane-to-methanol conversion. Restricting the dataset to catalytically relevant systems eliminates inactive catalysts and enables descriptor discovery within the chemically meaningful region of the catalyst space.

Electronic, geometric, and charge-related descriptors were extracted from the DFT calculations. Redundant features were first removed using Pearson correlation analysis (\(|r|>0.90\)), and the remaining descriptors were ranked using Mutual Information (MI) and Random Forest (RF) importance. Features consistently identified by both approaches were selected as SISSO inputs to construct compact symbolic descriptors for the free energies of the elementary MTM reaction steps. This workflow reduces feature redundancy and overfitting while yielding physically interpretable descriptors that capture the electronic and structural factors governing catalytic activity.

\subsection{SISSO-Derived Descriptors for Reaction Free Energies}

SISSO generated compact two-dimensional symbolic descriptors for the four elementary steps of methane-to-methanol conversion. The corresponding descriptor equations are provided in the Supporting Information. The following discussion focuses on the physical interpretation of the selected electronic and geometric variables and their relationship with the calculated reaction free energies.

\subsubsection{CH$_4$(g)$\rightarrow$CH$_4^*$ ($\Delta G_1$)}

The descriptor for methane adsorption contains electronic variables, including Bader charges, work function, and parameters associated with the transition-metal electronic structure. These variables reflect the electronic environment of the active site and may be associated with charge redistribution and the interaction between methane and the catalyst. The SISSO model reproduces the DFT-calculated adsorption free energies with an RMSE of 0.035 eV and an $R^2$ of 0.872, indicating a good agreement between the predicted and calculated values within the investigated dataset. The selected descriptor suggests that the electronic characteristics of the active site are important for describing methane adsorption energetics.

\subsubsection{CH$_4^*\rightarrow$CH$_3^*$+OH$^*$ ($\Delta G_2$)}

For C--H bond activation, the selected descriptor combines electronic and geometric characteristics of the active site. In addition to variables associated with the electronic structure of the isolated metal atom, it incorporates local structural parameters related to the reacting C--H bond and the metal coordination environment. This combination suggests that both the electronic properties and local adsorption geometry are relevant to describing the energetics of methane C--H activation. The resulting model reproduces the DFT-calculated reaction free energies with an RMSE of 0.379 eV and an $R^2$ of 0.777.

\subsubsection{CH$_3^*$+OH$^*\rightarrow$CH$_3$OH$^*$ ($\Delta G_3$)}

The descriptor for methanol formation places greater emphasis on local coordination geometry while retaining electronic variables associated with metal--oxygen interactions. These selected features suggest that the energetics of C--O bond formation are influenced by the adsorption configuration and the electronic environment of the transition-metal--oxygen active site. The SISSO model predicts the reaction free energies with an RMSE of 0.480 eV and an $R^2$ of 0.831.

\subsubsection{CH$_3$OH$^*\rightarrow$CH$_3$OH(g) ($\Delta G_4$)}

For methanol desorption, the optimal descriptor reflects the combined contribution of adsorption geometry and electronic stabilization. The selected variables indicate that the local structural environment and electronic interactions of the adsorbed methanol species are relevant to describing its desorption energetics. The corresponding model achieves an RMSE of 0.311 eV and an $R^2$ of 0.845.

Figure~\ref{fig:SISSO_parity} compares the SISSO-predicted and DFT-calculated reaction free energies for the four elementary steps. The predicted values show good agreement with the corresponding DFT results, as reflected by their proximity to the parity line. Among the four models, methane adsorption ($\Delta G_1$) exhibits the lowest prediction error, while the models for the other elementary steps also capture the principal energetic trends within the investigated dataset. Overall, these results indicate that a compact set of electronic and structural descriptors can provide a useful representation of the reaction free energies associated with methane oxidation on MXene-supported single-atom catalysts.

\subsection{Multitask SISSO Model for the Methane Oxidation Pathway}

To develop a unified descriptor framework for the methane oxidation pathway, multitask SISSO regression was performed by simultaneously considering methane adsorption ($\Delta G_1$), C--H bond activation ($\Delta G_2$), methanol formation ($\Delta G_3$), and methanol desorption ($\Delta G_4$) as four related learning tasks. Unlike the independently trained SISSO models, the multitask approach identifies a common low-dimensional descriptor space with task-specific regression coefficients. This framework allows the four reaction steps to be described using shared physicochemical features while retaining their individual energetic characteristics. Importantly, all candidate features were derived exclusively from the intrinsic properties of the catalyst and the pre-adsorbed $O^*$ intermediate. Thus, the descriptors do not require methane adsorption or calculations involving CH$_x$ intermediates, providing the possibility of estimating the reaction free energies before explicitly performing methane-related DFT calculations.

The optimal multitask model identified the following common descriptors:

\begin{equation}
d_1=
\left(
\frac{E_{p-d}^{\mathrm{O^*-SA}}}
{E_p^{\mathrm{O^*}}}
\right)
\sqrt{ (\Phi_{\mathrm{WF}})},
\end{equation}

\begin{equation}
d_2=
\frac{E_d^{\mathrm{SA}}+E_p^{\mathrm{O^*}}}
{E_p^{\mathrm{O^*}}\,\times d_{\mathrm{SA-O^*}}}.
\end{equation}

Here, $E_{p-d}^{\mathrm{O^*-SA}}$ denotes the energy separation between the $p$-band center of the adsorbed oxygen and the $d$-band center of the single-atom active site,  (\(\Phi_{\mathrm{WF}}\))  is the catalyst work function, and $d_{\mathrm{SA-O^*}}$ is the single atom--oxygen bond length. Both descriptors therefore rely exclusively on the electronic structure and local geometry of the oxygen-activated catalyst. Descriptor $d_1$ combines the O$^*$--SA $p$--$d$ energy separation with the work function, incorporating electronic characteristics associated with the interaction between the oxygen intermediate and the active site. Descriptor $d_2$ combines the single-atom $d$-band center, oxygen $p$-band center, and SA--O bond distance, reflecting the combined contribution of electronic and geometric features to the reaction energetics. These interpretations describe the variables selected by SISSO and should not be regarded as direct measures of charge transfer or orbital hybridization.

\begin{figure}
    \centering
    \includegraphics[width=0.5\linewidth]{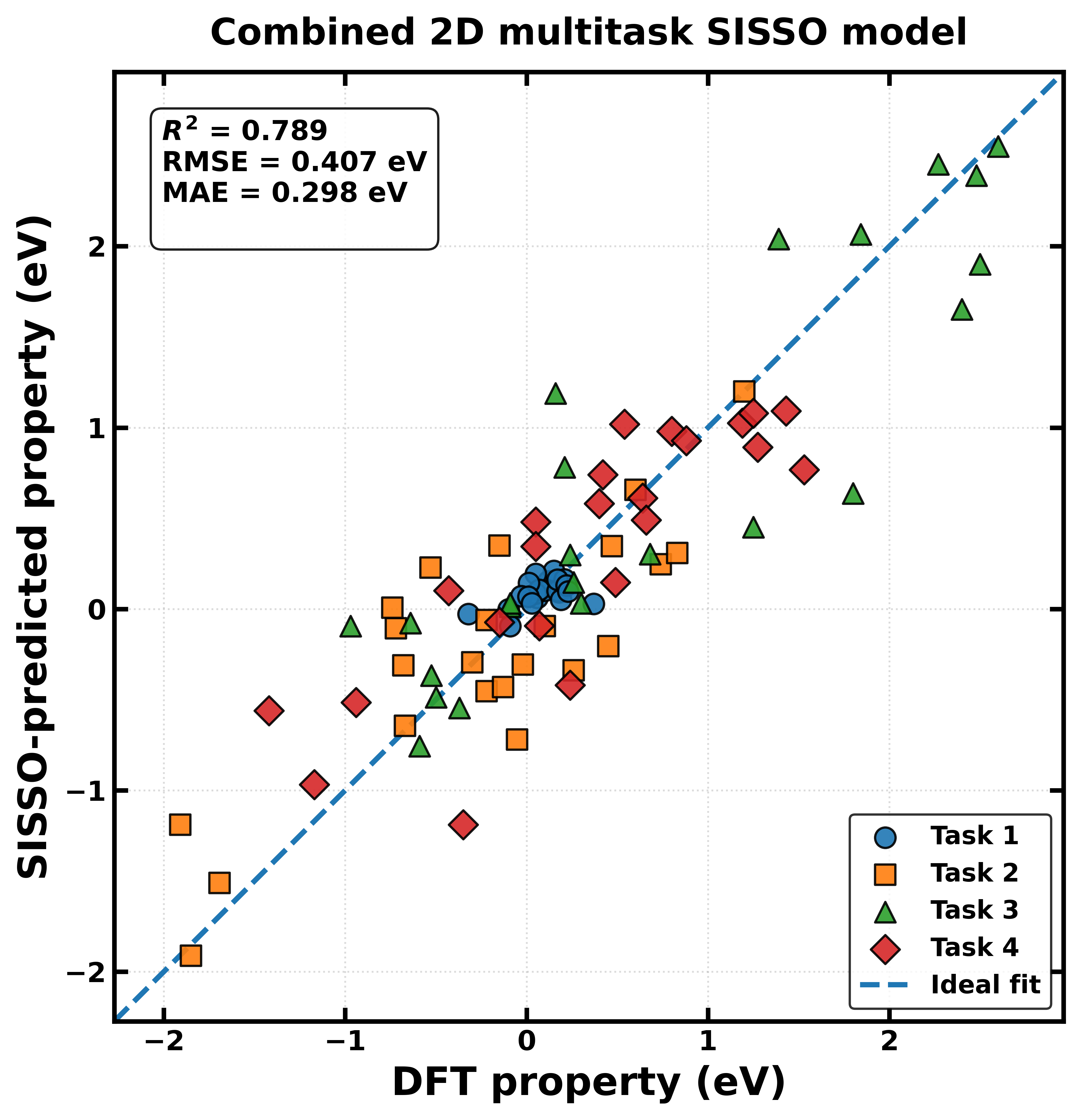}
    \caption{Parity plot comparing DFT-calculated and multitask SISSO-predicted free energies for the four elementary reaction steps involved in direct methane oxidation to methanol. Different symbols denote the four reaction steps, while the dashed line represents perfect agreement between prediction and DFT calculations.}
    \label{fig:multitask_SISSO}
\end{figure}

The multitask SISSO model achieves an overall RMSE of 0.407 eV, an MAE of 0.298 eV, and an overall $R^2$ of 0.789 (Figure~\ref{fig:multitask_SISSO}). The parity plot shows agreement between the DFT-calculated and SISSO-predicted free energies across the four elementary reaction steps, indicating that the common descriptor space captures relevant energetic trends within the investigated dataset.

Although the multitask model exhibits a higher prediction error than some of the independently trained SISSO models, this difference is expected because a common descriptor space is used to represent four chemically distinct elementary reactions. Nevertheless, the multitask framework provides a unified and physically interpretable representation of the reaction free energies. Notably, the selected descriptors depend only on the electronic structure and local geometry of the oxygen-activated catalyst, suggesting that these catalyst properties contain useful information for estimating the energetics of methane adsorption, C--H activation, methanol formation, and product desorption. This approach offers a potentially efficient strategy for preliminary catalyst screening and prioritization, reducing the need for explicit DFT calculations of every methane-related intermediate. However, the predictions remain limited to the thermodynamic quantities and chemical space represented in the training dataset and do not directly establish activation barriers, reaction kinetics, or overall methanol selectivity.

\subsection{Electronic Structure and Methane C--H Activation}

To examine the electronic characteristics of the active sites associated with methane C--H activation, the projected density of states (PDOS) was analyzed for six representative catalysts: Co@V$_2$CS$_2$, Fe@V$_2$CS$_2$, Co@Mo$_2$CS$_2$, Cr@Mo$_2$CS$_2$, Fe@Mo$_2$CS$_2$, and Pt@Mo$_2$CS$_2$ (Figures~S5 and S6). The analysis focuses on the electronic structures of the adsorbed reactant configurations and provides qualitative insight into the electronic environment of the transition-metal--oxygen active sites. The corresponding C--H activation barriers were obtained independently from climbing-image nudged elastic band (CI-NEB) calculations and are reported as electronic energy differences between the highest-energy climbing image and the corresponding initial state, rather than as Gibbs free-energy barriers.

The total and projected DOS indicate that the electronic states near the Fermi level are predominantly contributed by the transition-metal $d$ orbitals and the $p$ orbitals of the adsorbed oxygen species, whereas the Mo/V and S atoms contribute mainly to the deeper valence states (Figure~S5). The methane-derived C-$p$ states are primarily located below the Fermi level. The orbital-resolved PDOS further reveals differences in the distribution and overlap of transition-metal $d$ and oxygen $p$ states among the selected catalysts (Figure~S6).

Among these systems, Co@V$_2$CS$_2$ exhibits appreciable overlap between Co-$d$ and O-$p$ states in the energy range of approximately $-2$ to $0$ eV relative to the Fermi level. The Co-$d_{z^2}$, $d_{xz}$, and $d_{yz}$ orbitals contribute to this region. Co@Mo$_2$CS$_2$ also exhibits Co-$d$/O-$p$ overlap, although its Co-$d$ states are comparatively more localized. A similar support-dependent variation is observed for the Fe-based catalysts: Fe@V$_2$CS$_2$ displays a greater contribution of Fe-$d$ states near the Fermi level and more pronounced overlap with O-$p$ states than Fe@Mo$_2$CS$_2$. These observations indicate that the supporting substrate influences the electronic structure of the transition-metal--oxygen ensemble.

The Pt- and Cr-based systems exhibit different electronic features. Pt@Mo$_2$CS$_2$ shows relatively broad Pt-$5d$ states and a comparatively lower density of states near the Fermi level. In contrast, Cr@Mo$_2$CS$_2$ exhibits more localized and strongly spin-polarized Cr-$d$ states, together with comparatively limited overlap with O-$p$ states near the Fermi level (Figure~S6). These differences illustrate the variation in the electronic structures of the selected active sites. However, the PDOS analysis alone does not establish the extent of charge transfer or the stabilization of the transition state.

The CI-NEB calculations provide the corresponding electronic activation barriers for methane C--H cleavage. Co@V$_2$CS$_2$ exhibits the lowest barrier of 0.40 eV, followed by Fe@V$_2$CS$_2$ (0.50 eV) and Co@Mo$_2$CS$_2$ (0.65 eV). Pt@Mo$_2$CS$_2$ and Fe@Mo$_2$CS$_2$ exhibit barriers of 0.73 and 0.75 eV, respectively, whereas Cr@Mo$_2$CS$_2$ has the highest barrier of 1.20 eV. The relatively low barriers of Co@V$_2$CS$_2$ and Fe@V$_2$CS$_2$ occur alongside their appreciable near-Fermi transition-metal $d$--O-$p$ contributions. Conversely, Cr@Mo$_2$CS$_2$, which exhibits more localized Cr-$d$ states and comparatively limited near-Fermi overlap, has a substantially higher barrier. These observations reveal a qualitative correspondence between the electronic structures of the adsorbed reactant configurations and the calculated C--H activation barriers. Nevertheless, this comparison does not establish a quantitative correlation or demonstrate that the observed orbital overlap directly determines the activation barrier. In particular, the present PDOS analysis is based on the reactant configurations rather than the transition states and therefore cannot independently establish the role of individual orbital interactions in transition-state stabilization.

The highest-energy climbing images obtained from the CI-NEB calculations were used to estimate the electronic activation barriers. Although the climbing-image procedure identifies the highest-energy configuration along the calculated minimum-energy pathway, vibrational frequency calculations were not performed to independently verify the first-order saddle-point character of these configurations. Accordingly, the reported values are interpreted as CI-NEB-derived electronic activation energies rather than fully verified Gibbs activation barriers.

To further examine the finite-temperature structural stability of the selected single-atom catalysts, ab initio molecular dynamics (AIMD) simulations were performed in the NVT ensemble at 300 K for 10 ps, with a time step of 1 fs, for Co@Mo$_2$CS$_2$, Co@V$_2$CS$_2$, and Fe@V$_2$CS$_2$ (Figure S8). The simulations indicate that the transition-metal atoms remain anchored to their respective supports throughout the simulation period, with no significant structural disruption observed. These results provide additional evidence for the structural persistence of these three selected SAC configurations under the simulated room-temperature conditions. However, the AIMD results are limited to the  simulation timescale and should not be interpreted as establishing long-term thermodynamic stability.

The calculated barriers can also be considered in the context of previously reported single-atom catalysts. Gao \textit{et al.} reported a methane C--H activation barrier of 0.40 eV for Ni$_1$/$\alpha$-Al$_2$O$_3$(0001), which decreased to 0.11 eV after zero-point energy correction.\cite{Gao2017} Tomar \textit{et al.} reported a barrier of 0.50 eV for Pd$_1$/CeO$_2$(111).\cite{Tomar2024} The barriers obtained for Co@V$_2$CS$_2$ (0.40 eV) and Fe@V$_2$CS$_2$ (0.50 eV) are comparable in magnitude to these reported values. However, direct comparisons should be treated with caution because of differences in catalyst structures, computational methodologies, and energy corrections. Notably, replacing the Mo$_2$CS$_2$ support with V$_2$CS$_2$ reduces the calculated electronic activation barrier by 0.25 eV for both Co- and Fe-based catalysts, indicating a substantial support-dependent variation in methane activation energetics.

It is important to distinguish the electronic-structure analysis and activation barriers discussed above from the SISSO-derived descriptors presented in this work. The PDOS provides a qualitative representation of the electronic states in the adsorbed reactant configurations, whereas the CI-NEB calculations determine the electronic energy barriers for C--H cleavage. In contrast, the SISSO models describe the reaction free energies using selected electronic and geometric properties of the catalyst systems. Thus, the SISSO descriptors are not direct measures of orbital hybridization, charge transfer, or C--H activation barriers. These complementary analyses provide insights into the electronic structure, activation energetics, and thermodynamic properties of the investigated catalysts without assigning the observed catalytic trends to a single electronic descriptor.


\section{Conclusions}
In this work, we established a multiscale computational framework that integrates density functional theory (DFT), transition-state calculations, projected density-of-states (PDOS) analysis, and interpretable machine learning based on SISSO to elucidate the mechanism of direct methane-to-methanol conversion over MXene-supported single-atom catalysts. Thermodynamic screening identified Co@Mo$_2$CS$_2$, Co@V$_2$CS$_2$, and Fe@V$_2$CS$_2$ as the most promising catalysts, and nudged elastic band calculations showed that Co@V$_2$CS$_2$ has the lowest C--H activation barrier of 0.40~eV. PDOS analysis indicates that stronger hybridization between the transition-metal \(d\) states and oxygen \(p\) states near the Fermi level promotes charge redistribution during C--H activation, providing an electronic origin for the predicted catalytic performance.

Beyond identifying candidate catalysts, this work yields physically interpretable descriptors for each elementary step. SISSO reproduced the DFT-based screening using only inexpensive elemental, electronic, and structural descriptors, eliminating the need for explicit methane adsorption calculations during the initial screening stage. Moreover, the multitask SISSO model identified a common descriptor space that describes methane adsorption, C--H activation, methanol formation, and product desorption using descriptors derived solely from the oxygen-activated catalyst. This suggests that key factors governing methane oxidation are encoded in the electronic structure and local coordination of the catalyst prior to methane adsorption. The SISSO-derived descriptors were obtained for a defined set of 12 single-atom species on four supports, and their transferability to other metals and supports remains to be tested.

Overall, Co@V$_2$CS$_2$ emerges as the most promising theoretical candidate among the systems examined, combining a low C--H activation barrier with favorable methanol formation and product desorption and suppressed overoxidation. More broadly, the combination of first-principles calculations with interpretable symbolic regression offers a computationally efficient route for the rational design and accelerated discovery of single-atom catalysts for selective methane oxidation and related transformations.

Nevertheless, the present study is entirely theoretical. The supports are modeled as fully O- or S-terminated slabs; although literature studies support the energetic and structural viability of Mo$_2$CS$_2$ and V$_2$CS$_2$, their experimentally achievable phases and surface terminations remain to be established. Likewise, the stability and dispersion of isolated Co and Fe atoms and the preservation of the predicted active sites under methane oxidation conditions require experimental verification. Therefore, the identified systems should be regarded as theoretically promising candidates rather than experimentally validated catalysts. Experimental studies will be necessary to establish their practical stability, catalytic activity, and selectivity under relevant reaction conditions.


\section{Acknowledgment}
This work was supported by KIST (Korea Institute of Science and Technology) Institutional Program: Global Knowledge Platform Research Project (26Z0100)

\section{Data and Software Availability}
All data used for training SISSO models, along with SISSO input files, are available in a machine-readable format in the Supporting Information.

\begin{suppinfo}
 Crystal strcuture; Binding energies of $V_2CT_2-TM_{SA}$; SISSO descriptor; Free enenrgy profile and Density of states plots and AIMD plots.
\end{suppinfo}

\begin{tocentry}

\end{tocentry}


\clearpage
\newpage

\bibliography{Methane1}

\end{document}